\documentclass[preprint,3p,twocolumn]{elsarticle}
\usepackage{geometry}
\usepackage{fancyhdr}
\usepackage{amssymb}
\usepackage{amsmath}
\usepackage{url}

\biboptions{comma,square,sort&compress}

\begin{document}

\begin{frontmatter}


\title{On the effect of kinetic undercooling and interface anisotropy on the occurrence of banding in rapid solidification of alloys}

\author[a,b]{Jos\'e~Mancias}
\author[b]{Rouhollah~Tavakoli}
\author[a,c,d]{Raymundo~Arr\'oyave}
\author[b]{Damien~Tourret}

\affiliation[a]{organization={Department of Materials Science and Engineering},
            addressline={Texas A\&M University}, 
            city={College Station},
            postcode={77843}, 
            state={TX},
            country={USA}}

\affiliation[b]{organization={IMDEA Materials},
            city={Getafe},
            postcode={28906}, 
            state={Madrid},
            country={Spain}}

\affiliation[c]{organization={J. Mike Walker ’66 Department of Mechanical Engineering},
            addressline={Texas A\&M University}, 
            city={College Station},
            postcode={77843}, 
            state={TX},
            country={USA}}

\affiliation[d]{organization={Wm Michael Barnes '64 Department of Industrial and Systems Engineering},
            addressline={Texas A\&M University}, 
            city={College Station},
            postcode={77843}, 
            state={TX},
            country={USA}}

\begin{abstract}

The formation of banded microstructures during rapid solidification has been widely observed in aluminum alloys but has not been reported in other common alloy systems such as Fe-based alloys. These bands usually result from an oscillatory instability in a velocity range where the solid-liquid interface alternates between dendritic and planar growth. This instability has been attributed to the existence of a velocity range exhibiting a positive derivative of the growth temperature with respect to velocity, $dT^*/dV > 0$, i.e. a decrease of growth velocity with undercooling (driving force), due to the competing effects of solute trapping and kinetic undercooling. Here, we use a phase-field model that quantitatively captures solute trapping and kinetic effects over the full solidification velocity spectrum to simulate rapid solidification in Al-Cu and Fe-Cr alloys. By performing a systematic parametric study, we investigate the influence of the solid-liquid interface kinetic coefficient, $\mu_0$, and surface energy anisotropy, $\epsilon_s$, on the onset of banding and underlying microstructure formation kinetics.  Our results are consistent with the association of banding with a velocity range exhibiting a positive $dT^*/dV$, while showing that the solidus curve alone does not determine its occurrence.  A high $\mu_0$ and low $\epsilon_s$ are found to promote banding, thus contributing to explain the prevalence of the instability in specific alloys.  We observe distinct banding behaviors between Al–Cu and Fe–Cr alloys. In Al–Cu, banding is accompanied by cellular or dendritic patterning and solute segregation, with oscillation amplitude increasing with average growth velocity. In contrast, Fe–Cr (with artificially increased $\mu_0$ to induce banding) exhibits oscillatory yet nearly planar growth, with decreasing oscillation amplitude at higher velocities. Moreover, our results also confirm the effect of the release and diffusion of latent heat, which significantly reduces band spacing and leads to changes in the propagation of the banded patterns.

\end{abstract}

\begin{keyword}
Rapid solidification \sep  Metallic alloys \sep Phase-field modeling \sep Microstructure selection
\end{keyword}

\end{frontmatter}

\thispagestyle{fancy} 

\section{Introduction} \label{intro}

Additive manufacturing (AM) has sparked renewed attention to rapid solidification and its influence on the resulting microstructures, which in turn play a critical role in defining the mechanical performance and functionality of fabricated materials \cite{konig2023solidification, wang2016effect, shi2020microstructural, liu2022additive}. Although rapid solidification theory has clearly established the roles of solute trapping, kinetic undercooling, and interface stability \cite{dantzig2016solidification, kurz2023fundamentals}, the kinetics of morphological transitions between dendritic, cellular, or planar growth at high interface velocities remain less understood.

\begin{figure}[b!]
  \centering
  \includegraphics[width=.9\columnwidth]{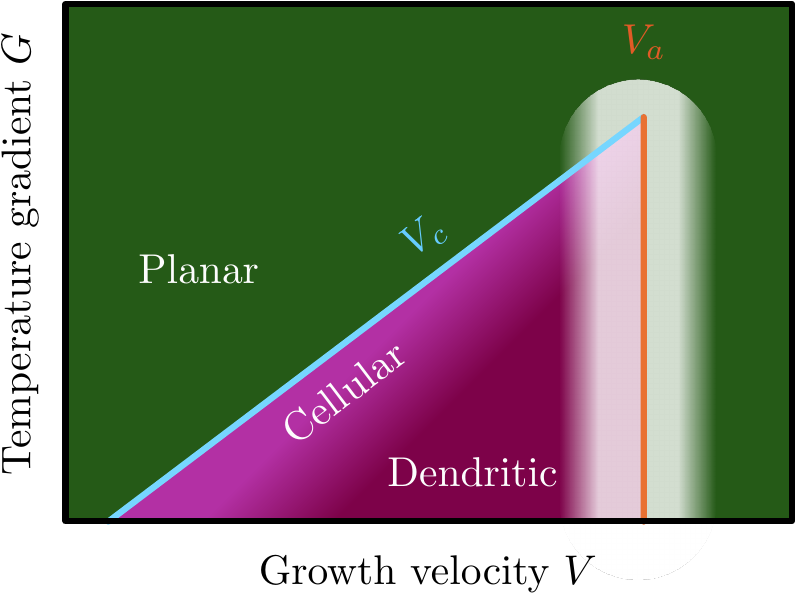}
  \caption{
  Typical microstructure selection map in the $(G,V)$ plane, with the faded (near-white) region indicating the vicinity of the absolute stability limit $V_a$.
  }\label{fig:gv_schem}
\end{figure}

Microstructure selection during solidification is commonly represented as a function of growth velocity $V$ and temperature gradient $G$, as shown in Figure~\ref{fig:gv_schem}. 
At low velocity, a planar interface becomes unstable and transitions to more complex morphologies (cellular or dendritic) when the growth velocity exceeds a critical value $V_c$. This threshold is usually calculated by the classical constitutional undercooling criterion \cite{tiller_redistribution_1953}, or the more accurate Mullins-Sekerka linear stability theory \cite{mullins_stability_1964}. Experimental studies have extensively documented this transition through {\it in situ} observations in both transparent organic model systems \cite{jackson1965transparent, losert1998evolution, akamatsu2016situ} and metallic alloys imaged using X-ray techniques \cite{mathiesen1999time, yasuda2004direct, nguyen2012interest, clarke2017microstructure}. 

At much higher velocities, a second regime of planar interface stability appears, beyond an upper threshold known as the absolute stability limit $V_a$, which is mostly independent of the thermal gradient $G$ \cite{mullins_stability_1964, trivedi1989solidification}. A more accurate estimation of this threshold corresponds to the velocity $V_{\max\{T_S\}}$ where the solidus temperature $T_S(V)$ is maximized, an effect attributed to the competing effects of solute trapping and kinetic undercooling \cite{tourret_morphological_2023, karma_interface_1993, kurz1996banded}. This has been confirmed experimentally, e.g. recently using laser spot melting and {\it in situ} synchrotron X-ray imaging of Ni-based alloys \cite{tourret_morphological_2023}, where dendritic patterns have been observed to persist within the intermediate velocity range $V_a < V < V_{\max\{T_S\}}$.

In several Al alloys \cite{carrard_about_1992, gill1993laser, kurz1996banded, mckeown2016time} and more recently in Mg-based systems \cite{bar2019laser, li2021microstructure}, distinct ``banded'' microstructures were observed, which result from an oscillatory morphological instability in this intermediate velocity regime.
Banded microstructures are characterized by alternating regions of distinct morphology and solute content. These include planar-like regions with nearly homogeneous supersaturated solute concentration, and patterned regions marked by solute segregation and, sometimes, the presence of fine secondary phase particles such as intermetallic phases. The resulting bands form nearly parallel to the isotherms that are typically oriented normal to the growth direction \cite{kurz1996banded}. 

Banded microstructures have been widely observed in rapidly solidified alloys using processing techniques such as splat quenching, melt spinning, and laser melting. Notably, they have been reported in a variety of aluminum-based systems --- including Al-Cu \cite{carrard_about_1992, williams1977microstructural, zimmermann1991characterization}, Al-Pd \cite{sastry1981metastable}, Al-Zr \cite{pandey1986microstructural}, Al-Fe \cite{gremaud1991banding}, and Al-Er \cite{gianoglio2020banded} --- as well as other binary alloys like Ag-Cu \cite{boettinger1984effect}. In several of these systems, experimental studies have shown that the width of the patterned, segregated portion of the band tends to decrease as the interface velocity increases \cite{gremaud1991banding, kurz_banded_1996}. 
More recently, band formation was observed {\it in situ} in laser-melted Al-Cu samples within a transmission electron microscope (TEM), providing direct measurements of growth velocity and the corresponding morphological transitions \cite{mckeown2016time}. 
These experiments were reproduced with great quantitative accuracy using a phase-field (PF) model recently proposed by Ji et al. \cite{ji_microstructural_2023,ji_quantitative_2024}.
In Mg alloys, banded microstructures induced by rapid solidification have also been identified in samples additively manufactured by laser powder bed fusion (LPBF)  \cite{bar2019laser, li2021microstructure}.
PF results confirmed that LPBF-relevant conditions promote the emergence of banded microstructures in a Mg alloy \cite{tourret2024emergence}.
However, in spite of the extensive and rapidly growing literature on additively manufactured microstructures, reported evidence of these banded microstructures in AM is scarce. To the best of our knowledge, they have never been identified in extensively studied alloy systems, such as steels. Although the underlying mechanisms of the oscillatory instability are understood (see Section~\ref{sec:banding}), the key properties that make an alloy prone to banding remain to be explored.

Here, our goal is to build a deeper understanding of the underlying mechanisms that drive or suppress banding instabilities, to clarify why banding is observed in some alloys and not in others, and to identify some of the key thermophysical properties that make an alloy prone to banding instability.
To do so, we use PF simulations to investigate morphological selection in the high-velocity regime in two binary alloy systems: Al-Cu and Fe-Cr.  We perform a parametric study of the effect of the kinetic coefficient and interface energy anisotropy. By comparing two alloys known to result in different mechanisms of transition from dendritic to planar growth near the absolute stability threshold (namely, with and without banding), we aim to deepen our understanding of microstructure selection in this velocity regime.

The article is organized as follows. 
First, in Section~\ref{sec:rapid}, we summarize the main theoretical concepts of rapid solidification and the state-of-the-art understanding of the banding mechanism. 
In Section~\ref{sec:meth}, we present the PF model, the simulation conditions, and the selection of alloys and parameters.
In Section~\ref{sec:results}, we present our main results, and in Section~\ref{sec:disc}, we discuss their implications, particularly in terms of alloy parameters and properties that promote or inhibit banding.
Finally, in Section~\ref{sec:conclusion}, we summarize our findings and major conclusions. 
\ref{sec:conv} contains the results of the preliminary convergence analysis and briefly discusses the suitability of the PF model to the alloys and conditions explored here. 

\section{Rapid solidification theory} \label{sec:rapid}

\subsection{Solid-liquid interface departure from equilibrium} 

In solidification theory, rapid solidification describes a regime where the solid-liquid interface departs significantly from equilibrium as a result of a high growth velocity $V$ \cite{kurz2023fundamentals, dantzig2016solidification}. The onset of this behavior depends on the alloy system and may vary among solute species, although in most conventional metallic alloys, it occurs at velocities on the order of $V \approx 1$ m/s. 

One of the defining phenomena in this regime is solute trapping, wherein the solid phase incorporates the solute at concentrations that exceed its equilibrium solubility. As the velocity of the interface increases, the solute partition coefficient $k_V = c_s / c_l$, defined as the ratio of solute concentrations in the solid ($c_s$) and liquid ($c_l$) at the interface, deviates from its equilibrium value $k_e$ and approaches unity as $V$ approaches and exceeds a characteristic diffusion velocity $V_d$. 
Thus, the solidus and liquidus boundaries of the phase diagram converge toward the $T_0$-line. The velocity dependence of the partition coefficient $k_V$ and the magnitude of the liquidus slope $m_V$ (here considering $k_V \leq 1$ and $m_V > 0$) is typically described by the continuous growth model (CGM) \cite{aziz1982model, aziz1988continuous, boettinger1986science}:
\begin{equation} \label{eq_kV}
    k_V = \frac{k_e + V/V_d}{1+V/V_d}
\end{equation}
\begin{equation} \label{eq_mVme}
    \frac{m_V}{m_e} = \frac{1 - k_V + [k_V + (1-k_V)\alpha] \ln{[(k_V/k_e)]}}{1-k_e}
\end{equation}
Here, $k_e$ and $m_e$ denote the equilibrium values of the partition coefficient $k_V$ and liquidus slope $m_V$, which are valid as long as $V \ll V_d$. The parameter $\alpha$ represents the solute drag coefficient, quantifying the resistance to interface motion due to solute accumulation. In this study, for consistency with the PF model, we use $\alpha = 0.645$ (see Sec.\,IV.B in \cite{ji_quantitative_2024}), and the characteristic diffusion velocity is given by
\begin{equation}\label{eq:vd}
    V_d \approx 0.356 \,\frac{\ln (1/k_e)}{(1-k_e)} V_d^0,
\end{equation}
where $V_d^0 = D_L / W_0$, with $D_L$ the solute diffusivity in the liquid and $W_0$ the physical width of the solid-liquid interface.

Another hallmark of rapid solidification is kinetic undercooling, in which the interface temperature $T$ decreases with increasing interface velocity. This deviation arises from the finite time required to incorporate atoms at the advancing front. 
As a result of both the solute trapping and kinetic undercooling, the liquidus ($T_L$) and solidus ($T_S$) temperatures become velocity dependent. For a planar interface, neglecting curvature undercooling, for a dilute binary alloy, they are given by:

\begin{equation} \label{tliquidus}
    T_L(V) = T_M - m_Vc_\infty - \frac{V}{\mu_k}
\end{equation}
\begin{equation} \label{tsolidus}
    T_S(V) = T_M - \frac{m_V}{k_V} c_\infty - \frac{V}{\mu_k}
\end{equation}

\noindent In these expressions, $c_\infty$ is the nominal solute concentration of the alloy, $\mu_k$ is the interface kinetic coefficient, and $T_M$ is the melting temperature of the solvent. Solute trapping can be studied through compositional analysis of rapidly solidified materials \cite{kittl2000complete}, but direct measurement of kinetic undercooling is much more challenging. The difficulty arises from the need to establish a precise relationship between interface velocity and temperature under conditions of deep undercooling \cite{willnecker1989evidence, lum1996high}.

Another characteristic feature of rapid solidification is the morphological transition from dendritic to planar growth, which occurs when the interface velocity exceeds the absolute stability threshold, $V_a$. This threshold can be estimated by extending the Mullins-Sekerka linear perturbation theory into the high-undercooling regime \cite{mullins_stability_1964, trivedi1989solidification}, giving the following expression:
\begin{equation} \label{eq:absolutestability}
    V_a \approx \frac{D_L m_V c_\infty [1-k_V]}{k_V^2 \Gamma_{\rm sl}}
\end{equation}
In this expression, $\Gamma_{\rm sl}$ denotes the Gibbs-Thomson coefficient of the solid-liquid interface. Because both the solute partition coefficient $k_V$ and the liquidus slope $m_V$ are velocity-dependent, Eq.\,\eqref{eq:absolutestability} provides only an implicit definition of the absolute stability threshold $V_a$. As such, it serves primarily to estimate the order of magnitude of $V_a$. A more precise evaluation is typically obtained by identifying the maximum value of the solidus temperature $T_S(V)$ from Eq.~\eqref{tsolidus} \cite{carrard_about_1992, karma_interface_1993, kurz1996banded, tourret_morphological_2023}.

Sometimes, microstructures that develop at velocities $V\approx V_a$ undergo an oscillatory growth, alternating between cellular or dendritic morphologies and planar fronts. This process produces banded patterns oriented perpendicular to the thermal gradient \cite{carrard1992banded, karma_interface_1993, kurz1996banded}. The underlying mechanisms and current understanding of the oscillatory instability---the central focus of the present article---are further described in Section~\ref{sec:banding}. 

\subsection{Dendrite tip operating state} \label{sec:kgt}

As shown schematically in Fig.~\ref{fig:gv_schem}, a planar solid-liquid interface remains morphologically stable when the interface velocity $V$ either exceeds the absolute stability threshold $V_a$ or falls below the constitutional undercooling threshold $V_c$ \cite{tiller_redistribution_1953, mullins_stability_1964}, where:
 \begin{equation} \label{eq:const_underc}
    V_c = \frac{D_L G \,k_V}{m_V(1-k_V)c_\infty} \approx \frac{D_L G \,k_e}{m_e(1-k_e)c_\infty} 
\end{equation}

In both regimes where the interface remains planar ($V < V_c$ and $V > V_a$), steady-state solute conservation dictates that the interface stabilizes at the solidus temperature.

In the velocity range $V_c < V < V_a$, the planar interface is morphologically unstable. Near $V \approx V_c$, growth is typically cellular, whereas for $V \gg V_c$, dendritic structures dominate. The undercooling (the temperature below $T_L$) experienced by the dendrite tip in this regime, and its associated radius $R$, are highly sensitive to the interface velocity. These quantities can be estimated by combining solute diffusion in the liquid, e.g., via the Ivantsov solution \cite{gp_ivantsov_notitle_1947}, which imposes a constraint on the product $RV$, with an additional tip selection condition. This condition can be provided by solvability theory \cite{barbieri1989predictions} or, more approximately, by marginal stability analysis \cite{mullins_stability_1964, langer1977stability, langer1978theory}, both of which relate to the product $R^2V$.

A widely used framework that incorporates these effects is the KGT (Kurz-Giovanola-Trivedi) model \cite{kurz_theory_1986, rappaz_analysis_1990}, expressed as
\begin{equation} \label{KGT_main}
\frac{4\pi^2 \Gamma_{\rm sl}}{R^2} - \frac{2}{R} 
\frac{\text{Pe}\, m_V c_\infty (1 - k_V) \xi (\text{Pe}, k_V)}
{1 - \left[ (1 - k_V) {\rm Iv}({\rm Pe}) \right]}
+ G = 0
\end{equation}
where
\begin{equation} \label{KGT_second}
    \xi({\rm Pe}, k_V) = 1-\frac{2k_V}{\sqrt{1+(2\pi/{\rm Pe})^2} - 1 + 2k_V}
\end{equation}
Here, the Péclet number is defined by ${\rm Pe} = RV / (2D_L)$, and the corresponding tip temperature is given by
\begin{equation} \label{KGTTipTemperature}
T^* = T_M - \frac{m_V c_\infty}{1-(1-k_V){\rm Iv}({\rm Pe})} - \Gamma_{\rm sl}\kappa - \frac{V}{\mu_k}
\end{equation}
where $\kappa$ denotes the tip curvature, and ${\rm Iv}({\rm Pe})$ is the Ivantsov solution for steady-state solute diffusion ahead of a parabolic tip \cite{gp_ivantsov_notitle_1947}.

In three dimensions (3D), the model is expressed with $\kappa = 2/R$ and ${\rm Iv}_{\rm 3D}({\rm Pe}) = {\rm Pe}\,\exp({\rm Pe})\,{\rm E}_1({\rm Pe})$, where ${\rm E}_1(z) = \int_{z}^\infty \exp(-t)/t\,dt$. In this study, however, we also employ a two-dimensional (2D) version of the KGT model to match the dimensionality of the PF simulations. In 2D, the curvature is $\kappa = 1/R$, and the Ivantsov function ${\rm Iv}_{\rm 2D}({\rm Pe}) = \sqrt{\pi {\rm Pe}}\,\exp({\rm Pe})\,{\rm erfc}(\sqrt{\rm Pe})$, with ${\rm erfc}(z) = 1 - (2/\sqrt{\pi}) \int_{0}^{z} e^{-t^{2}}\,dt$.
As shown in Section~\ref{sec:results}, the 2D formulation predicts greater undercooling at low velocities compared to 3D, although these differences decrease at higher $V$. The system of equations \eqref{KGT_main}-\eqref{KGTTipTemperature} may be solved numerically by fixing $V$ and iteratively solving for ($T,R$). The resulting $R(V) \to \infty$ as $V$ approaches either $V_c$ or $V_a$ \cite{kurz_theory_1986, rappaz_analysis_1990}, while the respective $T(V)$ approaches $T_S(V)$.

Note that here we use a generalization of the notation $T^*$, which not only represents the temperature of the dendrite tip for $V_c < V < V_a$, but also denotes the temperature of the planar front, i.e. the solidus temperature $T_S(V)$, for $V\leq V_c$ or $V\geq V_a$, as represented by a thick green dashed transparent line in Fig.~\ref{fig:solidificationTheoryBanding}.

\subsection{Banding instability} \label{sec:banding}

\begin{figure}[b!]
  \centering
  \includegraphics[width=\columnwidth]{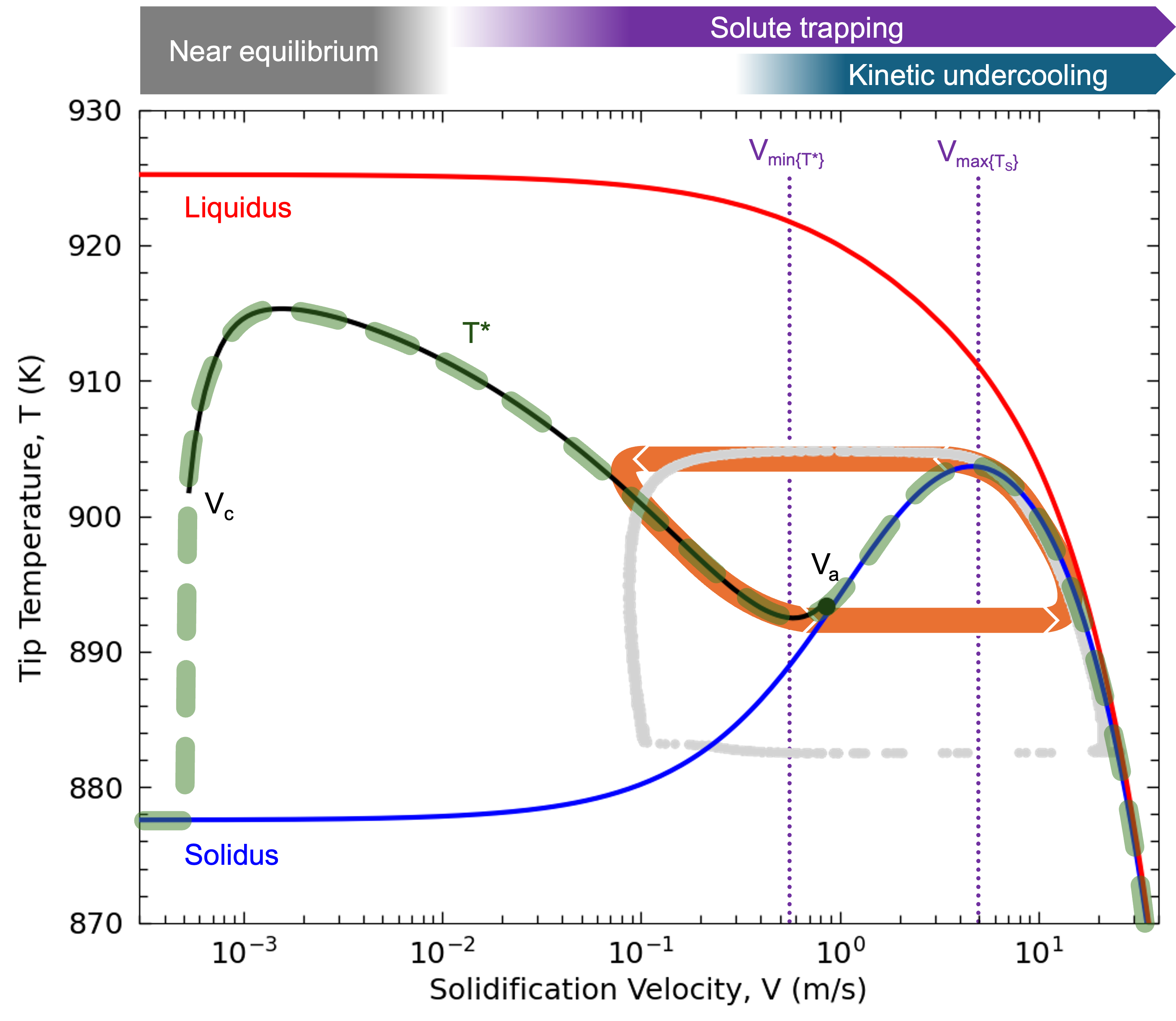}
  \caption{
  Oscillatory banding cycle in the $(V,T)$ plane, here illustrated for an Al-Cu alloy.
  Liquidus $T_L(V)$ (red solid) and solidus $T_S(V)$ (blue solid) lines, and dendrite tip temperature from the KGT model (black solid line) between constitutional undercooling ($V_c$) and absolute stability ($V_a$) velocities are calculated for an Al-3\,wt\%Cu alloy (see parameters in Section~\ref{sec:meth:alloys}).
  The solidification front temperature, $T^*$, i.e. the dendrite tip temperature for $V_c<V<V_a$ or the planar front (solidus) temperature for $V<V_c$ or $V>V_a$, is represented as a thick green dashed transparent line, with its local high-$V$ minimum $V_{\min\{T^*\}}$ and maximum $V_{\max\{T_S\}}$ marked with dotted vertical purple lines.
  The classical description of the banding instability (see, e.g., \cite{kurz1996banded}) is represented as the thick orange cycle.
  A phase-field simulated banding cycle for $V_p=0.96$~m/s is reported in gray dots. 
  }\label{fig:solidificationTheoryBanding}
\end{figure}

Analytical and numerical studies have shown that the origin of banding lies in the nonlinear coupling between solute trapping and interface undercooling \cite{carrard_about_1992, karma_dynamics_1992, karma_interface_1993, kurz_banded_1996}. This is illustrated schematically in Figure~\ref{fig:solidificationTheoryBanding}.

The occurrence of banding has been interpreted in terms of the existence---or absence---of a stationary solution for the temperature of the solidification front (dendrite tip or planar front) \cite{carrard_about_1992, karma_dynamics_1992, karma_interface_1993, kurz_banded_1996}. 
Essentially, for $V\approx V_a$, solute trapping dominates over interface kinetics, causing the solidus temperature $T_S(V)$ (see Eq.~\eqref{tsolidus}) to increase with velocity, hence leading to a regime where the solidification front should follow $dT^*/dV > 0$. 
As $V$ increases further, the effect of kinetic undercooling becomes dominant, causing a decrease of both solidus and liquidus temperatures, and hence leading to a local maximum of $T_S(V)$, at a velocity here denoted $V_{\max\{T_S\}}$.
In the classical description, branches with $dT^*/dV < 0$ are considered to support stable growth, while the intermediate branch with $dT^*/dV > 0$ is assumed to be unstable.
In a temperature gradient, if the velocity of isotherms falls within this unstable velocity range, this gives rise to an oscillation between the two stable branches for dendritic growth (at lower $V$) and planar growth (at higher $V$). 

This oscillation cycle was first described as an abrupt jump between two stable branches at constant temperature \cite{carrard_about_1992}, illustrated by the thick orange cycle in Fig.~\ref{fig:solidificationTheoryBanding}.
Later, theory and simulations revealed the crucial role of latent heat in determining band spacing \cite{karma_dynamics_1992, karma_interface_1993}. 
When latent heat is included, the spacing becomes insensitive to the thermal gradient \cite{karma_dynamics_1992, karma_interface_1993}, while neglecting latent heat yields a spacing that scales inversely with the gradient \cite{carrard_about_1992}.

Early PF simulations of rapid solidification qualitatively reproduced banding oscillations \cite{conti1998transition, conti1998heat, kim2001phase}, including the effect of the latent heat upon the band spacing \cite{conti1998heat}.
Recently, the model proposed by Ji et al. succeeded in quantitatively reproducing banding cycles in Al-Cu, matching {\it in situ} TEM observations \cite{ji_quantitative_2024}. They found that the onset of instability aligns well with the theoretical value of $V_a$, despite the fact that this condition arises from linear theory and does not explicitly account for anisotropies in the interfacial free energy or the kinetic coefficients \cite{langer1978theory, brener1992kinetic, bragard2002linking}.
This PF model has also shown promising results in predicting the occurrence of banding in AM of Mg alloys \cite{tourret2024emergence}, as observed in LPBF-printed samples \cite{bar2019laser, li2021microstructure}. 

Results of the PF model for an Al-3\,wt\%Cu alloy at an average growth velocity of 0.96~m/s (from the simulation presented later in this article) are represented with gray dots in Fig.~\ref{fig:solidificationTheoryBanding}.
These results illustrate that the actual cycle---accounting for solute transport kinetics, interface morphology, excess free energy, kinetic coefficient, and their anisotropies---only partially matches the classical description, notably exhibiting substantial deviation from it in the low-$V$ and low-$T$ sections of the cycle.

\section{Methods}\label{sec:meth}

It was recently shown that, while 1D simulations can overestimate the amplitude of banding cycles, 2D and 3D simulations yield similar cycles for Al-3wt\%Cu under the frozen-temperature approximation (see Fig.~18 in \cite{ji_quantitative_2024}). 
This comparison supports the use of 2D simulations to investigate the trends considered here. 
However, it does not establish quantitative agreement for Fe-Cr or for simulations including latent heat, and the corresponding transition velocities and morphologies will remain to be assessed in 3D.

\subsection{Phase-field model for rapid solidification} \label{method:phasefield}

We use the PF model for rapid solidification developed by Ji and colleagues \cite{ji_microstructural_2023,ji_quantitative_2024}.
This model compensates for artificial solute trapping that arises when employing a diffuse interface width $W$ greater than its reference value $W_0$ (a common practice for the sake of reducing computational cost) by introducing an increased solute diffusivity across the interface. By selecting an appropriate interpolation function for the solute diffusivity, one can maintain accurate predictions of velocity-dependent partition coefficient $k_V$ and liquidus slope $m_V$, even when using a scaling factor $S = W/W_0 > 1$.
This capability enables simulations that remain quantitatively consistent with the $S=1$ reference case while allowing coarser spatial discretization and larger computational time steps, thus capturing the evolution of interface morphology over experimentally relevant length and time scales. 

The following equations describe the dynamics of the phase field ($\phi$, with $\phi=+1$ in the solid and $\phi=-1$ in the liquid) and the solute concentration field ($c$) \cite{ji_quantitative_2024}:
\begin{align} \label{phi_pfm}
\tau(\mathbf{n})\frac{\partial \phi}{\partial t} = ~&
\vec\nabla \cdot\left[ W(\mathbf{n})^2\vec\nabla \phi\right] +\phi-\phi^3 \nonumber\\
&+\sum_{\eta=x,y}\left[ \partial_\eta \left( |\vec\nabla\phi|^2 W(\mathbf{n}) \frac{\partial W(\mathbf{n})}{\partial (\partial_\eta\phi)}\right) \right] \nonumber\\
&-\lambda g'(\phi)\left[ c+\frac{T-T_{\rm M}}{m_{\rm e}} \exp\big\{b[1+g(\phi)]\big\} \right] 
\end{align}
\begin{equation} \label{c_pfm}
\frac{\partial c}{\partial t} = \vec\nabla\cdot \left\{ D_{\rm L} q(\phi)c\vec\nabla[\ln c - bg(\phi)] \right\} ~,
\end{equation}
where $g(\phi) = 15(\phi - 2\phi^3/3 + \phi^5/5)/8$, $b=\ln(k_e)/2$, and $\lambda = a^0_1 SW_0 \frac{b}{(k_e -1)} \frac{m_e}{\Gamma_{\rm sl}}$, with $a^0_1 = 2 \sqrt{2} /3$. 
Assuming a negligible solute diffusivity in the solid ($D_S = 0$) and a constant diffusivity $D = D_L$ in the liquid, the interface is treated with an enhanced diffusivity defined by $D(\phi) = D_L q(\phi)$, where the interpolation function $q(\phi)$ is given as \cite{ji_quantitative_2024}:
\begin{equation} \label{q_phi_A}
    q(\phi) = A \frac{(1-\phi)}{2} - (A-1) \frac{(1-\phi)^2}{4}
\end{equation}

For each scaling factor $S = W/W_0 > 1$, the coefficient $A$ is selected using the method proposed in \cite{ji_quantitative_2024} and presented in \ref{sec:conv}, to ensure minimal deviation in $k_V$ and $m_V$ from the $S=1$ baseline across a broad range of solidification velocities.

Anisotropy in interfacial energy and kinetics is accounted for via direction-dependent functions $a_{\rm s}(\mathbf{n})$ and $a_{\rm k}(\mathbf{n})$, which modulate the excess interfacial free energy $\gamma(\mathbf{n}) = \gamma_0 a_{\rm s}(\mathbf{n})$ and the kinetic coefficient $\mu_k(\mathbf{n}) = \mu_0 a_{\rm k}(\mathbf{n})$. Here, $\gamma_0$ and $\mu_0$ are the isotropic (mean) values, and the interface normal is given by $\mathbf{n} = -\nabla \phi / |\nabla \phi|$. This leads to orientation-dependent interface width and relaxation time: $W(\mathbf{n}) = S W_0 a_{\rm s}(\mathbf{n})$ and $\tau(\mathbf{n}) = \tau_0 a_{\rm s}(\mathbf{n})^2 / a_{\rm k}(\mathbf{n})$, with $\tau_0 = (SW_0)^2 / (\Gamma_{\rm sl} \mu_0)$. In this work, we employ classical fourfold anisotropy functions of the form $a_s(\theta) = 1 + \epsilon_s \cos(4\theta)$ and $a_k(\theta) = 1 + \epsilon_k \cos(4\theta)$, with $\theta = \tan^{-1}(\partial_y \phi / \partial_x \phi)$.

Although the PF model is designed to be quantitative across a broad velocity range and convergence with respect to $(S,A)$ is carefully validated (see \ref{sec:conv}), the $k_V$ and $m_V$ relationships derived from the model may not precisely follow the analytical continuous growth model (CGM) expressions of Eqs~\eqref{eq_kV}-\eqref{eq_mVme} \cite{ji_microstructural_2023,ji_quantitative_2024}. Instead, PF-consistent forms of $k_V$ and $m_V$ can be extracted from the steady-state solution of the one-dimensional phase-field problem in a moving frame (see Appendix C of \cite{ji_quantitative_2024}).
These numerically derived curves can be substituted into the KGT model (Eqs\,\eqref{KGT_main}-\eqref{KGTTipTemperature}) or into Eq.~\eqref{tsolidus} for the solidus temperature $T_S(V)$ in place of the analytical CGM-based expressions. The results presented in this article consider PF-consistent $k_V$ and $m_V$ from such 1D steady-state calculations.

\subsection{Thermal conditions}\label{sec:meth:latent_heat}

For most simulations reported here, we adopt the frozen-temperature approximation (FTA), with the temperature field taken to be one-dimensional and given by:
\begin{equation} \label{eq:FTA}
    T(x,t) = T_0 + G(x-x_0-V_pt)
\end{equation}
where $G$ is the temperature gradient and $V_p$ is the imposed steady-state ``pulling'' velocity. The temperature $T_0$ corresponds to a reference point $x_0$ at the initial time $t=0$.

Alternatively, in order to study the effect of the surrounding thermal field on the occurrence of banding, we also perform simulations that include latent heat release and diffusion, following the approach detailed below.

For simplicity, we assume a one-dimensional temperature field along the $x$ direction, coupled to the 2D phase-field calculation through the transverse average of the latent heat source. 
Thus, we replace Eq.~\eqref{eq:FTA} with a dynamically evolving temperature field $T(x,t)$ coupled to the PF simulation. 
Following previous works \cite{song2018thermal, ji_quantitative_2024}, the temperature field is solved in the moving frame of velocity $V_p$ following:
\begin{equation}
    \frac{\partial T}{\partial t}
    = V_p \frac{\partial T}{\partial x}
    + D_{T} \frac{\partial^{2} T}{\partial x^{2}}
    + \frac{\Delta h_{f}}{c_{p}}
      \frac{1}{L_{y}}
      \int_{L_y}
      \frac{1}{2}\frac{\partial \phi}{\partial t} ~dy,
    \label{eq:thermal_PDE}
\end{equation}
\noindent where $D_{T}$ is the thermal diffusivity, here assumed equal in the solid and liquid phases, $\Delta h_{f}$ is the latent heat of fusion per unit volume, $c_{p}$ is the volumetric heat capacity, and $L_{y}$ is the size of the simulation domain in the transverse ($y$) direction. 
The considered thermal domain spans a length $L_{\mathrm{s}}$ much greater than the $x$-dimension $L_x$ of the domain for the simulation of the phase and concentration fields.
Dirichlet boundary conditions,
\begin{align}
    T(0,t) & = T_{\mathrm{cold}}  \nonumber\\
    T(L_{\mathrm{s}},t) &= T_{\mathrm{hot}} \equiv T_{\mathrm{cold}} + G\,L_{\mathrm{s}},
    \label{eq:BCs}
\end{align}
hold the temperatures at the cold and hot ends of the thermal domain.

\subsection{Application to various alloys} \label{sec:meth:alloys}

We consider binary alloys Al-3\,wt\%Cu and Fe-17\,wt\%Cr (surrogate for a 316L stainless steel) under $(G,V)$ conditions typical of laser powder bed fusion (LPBF) additive manufacturing. These alloys were chosen to highlight the differences between a system that is known to exhibit banding (Al-Cu) in contrast to the stainless steel alloy system in which banding instability is not usually present.
Alloy parameters are listed in Table~\ref{banding:PFM_params}.
Each alloy system is briefly discussed in the following subsections.
A brief discussion on the convergence and suitability of the selected PF model for these alloys appears in \ref{sec:conv}.

\begin{table*}[t!]
\centering
\begin{tabular}{| l | c | r | r | l |} 
\hline
  Parameter & Symbol & Al-Cu & Fe-Cr & Unit \\ \hline
  Nominal Solute Concentration & $c_\infty$ & 3 & 17 & wt\% \\
  Solvent Melting Temperature & $T_M$ & 933 & 1811 & K \\
  Equilibrium Liquidus Slope & $m_e$ & $2.6$ & $3.49$ & K/wt\% \\ 
  Equilibrium Partition Coefficient & $k_e$ & 0.14 & 0.791 & -- \\
  Gibbs-Thomson Coefficient & $\Gamma_{\rm sl}$ & $2.40$ & $3.47$ & $\times 10^{-7}$~K$\cdot$m \\
  Solute Diffusivity in Liquid & $D_L$ & $2.4$ & $3.0$ & $\times 10^{-9}$~m$^2$/s \\
  Interface Kinetic Coefficient & $\mu_0$ & $0.5$ & $0.3$ & m/s/K \\
  Kinetic Anisotropy Strength & $\epsilon_k$ & $0.1$ & $0.13$ & -- \\
  Capillary Anisotropy Strength & $\epsilon_s$ & $0.012$ & $0.018$ & -- \\
  Solid-Liquid Interface Thickness & $W_0$ & $1$ & $1$ & nm \\
  Temperature Gradient & $G$ & $5.0$ & 1.0 & $\times 10^{6}$~K/m \\
  Thermal Diffusivity & $D_T$ & $5.35$ & -- & $\times 10^{-5}$~m$^2$/s \\
  Ratio: Latent Heat / Heat Capacity & $\Delta h_f / c_p$ & $340.5$ & -- & K \\
  Thermal Domain Length & $L_s$ & $50$ & -- & $\mu$m \\
  Cold Boundary Temperature & $T_{cold}$ & $750$ & -- & K \\
  Diffuse Interface Thickness & $W$ & 5 & 5 & $W_0$ \\
  Interface Diffusivity Coefficient & $A$ & 12 & 11 & -- \\
  Grid Spacing & $\Delta x$ & 0.8 & 0.8 & $W$ \\
  Grid Size & $N_x$ & $3750$ & $4000$ & -- \\ 
  \multicolumn{1}{|r|}{(FTA)} & $N_y$ & $512$ & $4000$ & -- \\ 
  \multicolumn{1}{|r|}{(TFC)} & $N_y$ & $2560$ & -- & -- \\ \hline
\end{tabular}
\caption{Material and computational parameters used in phase-field simulations (FTA: Frozen temperature approximation; TFC: Thermal field calculation). 
}
\label{banding:PFM_params}
\end{table*}

\subsubsection{Al-Cu alloy}

Al-Cu alloys have been shown to exhibit banded microstructures during rapid solidification. This banding behavior has been directly observed in {\it in situ} transmission electron microscopy (TEM) experiments, offering a rare opportunity to benchmark simulation results against detailed experimental data \cite{mckeown2016time}.
In addition, the Al-Cu system has also been studied with PF modeling, including recent quantitative simulations \cite{ji_quantitative_2024}. This prior work provides a reliable foundation for selecting model parameters and validating simulation outputs. 
Alloy and simulation parameters used here for an Al-3\,wt\%Cu alloy are thus taken identical as in Ref.~\cite{ji_quantitative_2024}.

\subsubsection{Fe-Cr alloy}

To our knowledge, Fe-based alloys processed via rapid solidification methods --- such as welding, atomization, or additive manufacturing --- have not been reported to develop banded microstructures. Recent PF simulations \cite{mancias2025mapping} have indeed shown that the transition between the dendritic and planar growth regions does not yield any banded microstructures. This absence makes Fe-Cr a suitable model system to study and contrast with Al-Cu known to exhibit banding. 

Here, Fe-17\,wt\%Cr is used as a binary alloy surrogate for stainless steel 316L, which is a widely used engineering alloy, well-suited for fusion-based additive manufacturing techniques due to its favorable printability. This alloy also exhibits a relatively low absolute stability velocity ($V_a$) \cite{chadwick2021development}, which implies that it easily enters the rapid solidification regime across a broad spectrum of AM processes.
Moreover, this Fe-Cr alloy was already studied in previous works using PF simulations of rapid solidification \cite{pinomaa_significance_2020, mancias2025mapping}, which offers a useful reference point for comparison of our results.
The justification for approximating 316L stainless steel with a pseudo-binary Fe-Cr alloy is discussed in detail in \cite{pinomaa_significance_2020} and its cited references.
The alloy parameters used here are thus taken identically as in Refs.~\cite{pinomaa_significance_2020, mancias2025mapping}.

It is noteworthy that we are using a PF model for dilute binary alloys for a relatively concentrated alloy.
However, the liquidus and solidus lines of the Fe-Cr diagram remain nearly linear up to 17~wt\%\,Cr. Moreover, our primary aim is not to achieve exact reproduction of a concentrated multicomponent alloy, but rather to explore and explain trends and how alloy parameters affect the occurrence of banding instabilities.
The appropriateness of the dilute alloy model for the Fe-17~wt\%\,Cr alloy, in terms of model stability (i.e. absence of spurious minima in the phase field variable between $\phi=-1$ and $+1$), is also briefly discussed in \ref{sec:conv}.

\subsection{Numerical resolution}

The numerical resolution and implementation of the model are similar to those in previous works \cite{tourret2024emergence,mancias2025mapping}, where greater details can be found. 
Hence, here we only describe the main features of the solver, together with details relevant to later discussions of the present results.

\subsubsection{Phase-field solver}\label{sec:thermal_solver}

Equations~\eqref{phi_pfm} and \eqref{c_pfm} are numerically integrated using an explicit Euler time scheme, combined with centered finite differences for spatial discretization. The implementation leverages CUDA, a C-based parallel computing framework, enabling massively parallelized simulations across multiple GPUs. To mitigate the influence of artificial grid anisotropy, isotropic finite difference stencils are employed for the Laplacian and divergence terms, ensuring directional consistency up to second order in grid spacing $\Delta x$ \cite{ji2022isotropic}.

To maintain a steady representation of the advancing interface within the simulation domain, a moving frame of reference is used in the $x$-direction. Specifically, the point of highest temperature along the solid-liquid interface is anchored at a fixed position $x^*$ throughout the simulation. This reference point is selected sufficiently far from the liquid boundary to allow for a fully relaxed solute concentration profile, particularly in low-velocity conditions where solute partitioning is strongest.

Computational parameters are summarized in Table~\ref{banding:PFM_params}. The interface thickness is upscaled using $S=5$.
From the convergence analysis described in \ref{sec:conv}, following the procedure proposed in \cite{ji_quantitative_2024}, we selected $A=11$ for the Fe-Cr alloy, and kept $A=12$ for Al-Cu (for consistency with previous works \cite{ji_quantitative_2024}). 
The spatial resolution step is $\Delta x = 0.8W$, which provides sufficient accuracy for capturing the phase-field profile across the diffuse interface. 
In general,  the time step is selected based on the theoretical stability criterion of the explicit scheme, accounting for both solute diffusion and interface kinetics --- whichever imposes the stricter constraint --- with a multiplicative safety factor $R_t = 0.6$. 
In cases presented here, the most restrictive stability constraint is imposed by Eq.~\eqref{phi_pfm}, such that the time step is selected as $\Delta t=R_t\times \Delta x^2/(4\,\Gamma_{\rm sl}\,\mu_0)$.

\subsubsection{Thermal solver}\label{sec:thermal_solver}

A challenge in coupling PF and thermal solvers stems from the substantially different time scales for solute and heat transport. 
Indeed, for an Al-Cu alloy, the ratio of thermal and solute diffusivities $D_T/D_L>10^4$ (Table~\ref{banding:PFM_params}).
For relatively low growth rates, this may be addressed by solving the temperature field on a much coarser spatial grid while keeping a similar time step \cite{song2018thermal}.
But for rapid solidification, as the thermal length decreases inversely to the growth velocity, one may need to retain comparable spatial accuracy for the thermal field as for the solute field. 
In \cite{ji_quantitative_2024}, this was addressed by using both distinct (coarser) spatial and (finer) temporal discretization steps for the thermal problem.
Here, as we consider a 1D temperature field, we can afford to use a consistent spatial grid element size $\Delta x$ for both PF and thermal solvers, and only refine the time step for the thermal solver, $\Delta t_T$, compared to the time step for the phase and solute fields solver, $\Delta t$.

Thus, Eq.~\eqref{eq:thermal_PDE} is integrated with an explicit forward-Euler scheme on a domain of $N_{T} = L_{\mathrm{s}}/\Delta x + 2$ grid points (accounting for boundary conditions on both ends). In order to fulfill the stability condition on 
$\Delta t_{T}$, which is considerably more restrictive than for the PF time step $\Delta t$, the thermal solver is sub-cycled. 
Within each PF step, the thermal solver is advanced by $N_{\mathrm{sub}}$ smaller steps of duration $\Delta t_{T} = \Delta t / N_{\mathrm{sub}}$.
Hence, we used a thermal time step below its explicit stability limit $\Delta t_{T} \leq \Delta x^{2}/(2\,D_{T})$.
Under the conditions considered here, the PF solver time step, $\Delta t$, is in fact limited by the stability of Eq.~\eqref{phi_pfm}, which is more restrictive than that of Eq.~\eqref{c_pfm}.
This means that the number of sub-cycles does not need to be as high as $D_T/D_L$. 
Here, we used $N_{\mathrm{sub}} \approx 134$ thermal solver sub-steps per PF solver time step.

At the end of each PF solver step, after calculating the updated $\phi^{(n+1)}$, the $\partial\phi/\partial t$ in Eq.~\eqref{eq:thermal_PDE} is averaged along the $y$ direction as:
\begin{equation}
    \left.\frac{\partial \phi}{\partial t}\right|_{i}
    = \frac{1}{N_{y} \Delta t}
      \sum_{j=1}^{N_{y}}
      \left[\phi_{j,i}^{(n+1)} - \phi_{j,i}^{(n)}\right].
    \label{eq:dphidt}
\end{equation}
The thermal field is then advanced through $N_{\mathrm{sub}}$ sub-cycles following:
\begin{align}
    {T}_{\iota}^{(\eta+1)}
    = & T_{\iota}^{(\eta)}
     + \Delta t_T
      \Bigg[
        V_p \frac{T_{\iota+1} - T_{\iota-1}}{2\,\Delta x} \nonumber\\
      &  + D_T \frac{T_{\iota+1} - 2T_{\iota} + T_{\iota-1}}{\Delta x^{2}}
        + \frac{\Delta h_f}{2 c_p}\left.\frac{\partial \phi}{\partial t}\right|_{\iota}\,
      \Bigg]^{(\eta)},
    \label{eq:stage1}
\end{align}
after which the Dirichlet boundary conditions~\eqref{eq:BCs} are applied. 
In Eqs~\eqref{eq:dphidt}-\eqref{eq:stage1}, $(i,j)$ denote the discrete $(x,y)$ coordinates in the PF solver grid, $\iota$ is the discrete $x$ coordinate in the 1D thermal grid, $(n)$ corresponds to a time step of the PF solver, and $(\eta)$ to a (sub-)time step of the thermal solver.
Once all sub-cycles are complete, the temperature at each PF grid point is read from the 1D thermal array at the corresponding position in the moving frame. 

\subsection{Simulations}

All runs were initialized with a nearly flat solid-liquid interface. This interface was positioned at the solidus temperature for Fe-Cr and at the liquidus temperature for Al-Cu to match the procedure followed in \cite{ji_quantitative_2024}. To promote the morphological destabilization of the initially nearly-planar interface, a sinusoidal perturbation is imposed on the interface, with an amplitude of $3\Delta x$ and five full wavelengths along the lateral ($y$) direction. The phase field is initialized using the analytical 1D steady-state profile $\phi_0(x) = -\tanh\big[(x - x^*)/(\sqrt{2}W)\big]$, and the solute concentration field is set according to the corresponding equilibrium solution $c(x) = c_\infty \exp\big\{b[g(\phi(x)) + 1]\big\}$ \cite{ji_quantitative_2024}. Boundary conditions are periodic along the $y$-axis and no-flux along the $x$ (growth) direction.

To reflect realistic AM-relevant processing conditions, a temperature gradient $G = 10^6 \ \mathrm{K/m}$ is used for Fe-Cr and $G = 5\times10^6 \ \mathrm{K/m}$ for Al-Cu to match the conditions from \cite{ji_quantitative_2024}. The steady-state average velocity ranges are chosen to span microstructure morphologies from fully dendritic/cellular to fully planar growth regimes, potentially passing through a banding regime, with: %
\[
\begin{aligned}
&\text{Al-Cu:} \\ &~ V_p \in \{0.12, 0.46, 0.64, 0.96, 1.50, 2.00, 3.00, 4.00, 10.0\} \ \mathrm{m/s}, \\
&\text{Fe-Cr:} \\ &~ V_p \in \{0.02, 0.10, 0.20, 0.30, 0.40, 0.50, 0.80, 1.50, 2.50\} \ \mathrm{m/s}.
\end{aligned}
\]

\noindent Each simulation is run long enough to achieve steady-state microstructural evolution 
for each $V_p$ value.

In addition to performing PF simulations using the nominal alloy parameters (Table~\ref{banding:PFM_params}), we also performed parametric studies on the effect of the kinetic coefficient $\mu_0$ and of the excess energy anisotropy $\epsilon_s$ on the occurrence and characteristics of the banding. 
Hence, for the same ranges of $V_p$ listed above, we also performed simulations for $\mu_0=0.1$ and $0.3$~m/s/K for Al-Cu (nominal value: $0.5$~m/s/K), $\mu_0=0.4$ and $0.5$~m/s/K for Fe-Cr (nominal value: $0.3$~m/s/K), in order to explore the effect of $\mu_0$.
To assess the effect of the interface energy anisotropy, we performed another set of simulations based on Al-Cu parameters, but with $\epsilon_s=0.03$ and $0.04$, higher than the nominal value of $0.012$.

In addition to the simulations listed above, all performed with a linear thermal field following the FTA, we performed an additional set of simulations solving the coupled 1D thermal field (see Sec.~\ref{sec:meth:latent_heat} and \ref{sec:thermal_solver}) for the Al-3wt\%Cu alloy, considering nominal alloy parameters. 
The thermal field is initialized at $t = 0$ as the linear profile
$T(x) = T_{\mathrm{cold}} + \left(T_{\mathrm{hot}} - T_{\mathrm{cold}}\right) x/L_{\mathrm{s}}$ for $x \in [0, L_{\mathrm{s}}]$,
which is identical to the FTA profile. 
For these simulations, as well as the FTA simulations with nominal Al-Cu parameters, we performed two additional velocities $V_p = 5.0$ and $7.0$~m/s. 
These simulations were also performed in extended domains, i.e. with a higher $Ny=2560$ due to an observed potential size dependence of the results. 
For these wider simulations, we used a sinusoidal perturbation of the initial interface of amplitude $10\Delta x$ with 50 periods across the domain width.

Each of the resulting 85 PF simulations was executed on a high-performance computing node equipped with two Nvidia A100 GPUs and one Intel Xeon 8352Y (Ice Lake) CPU processor on the FASTER supercomputer at Texas A\&M University. For each simulation, both GPUs on a single node were used concurrently, with the CPU handling host-side operations; no multi-node parallelization was employed. The most computationally intensive case, namely for Fe-Cr at $V_p = 0.02$~m/s for a total time of 0.006~s, was completed in approximately 2.5~days.

\section{Results} \label{sec:results}

\begin{figure}[b!]
\centering
    \includegraphics[width=.94\columnwidth]{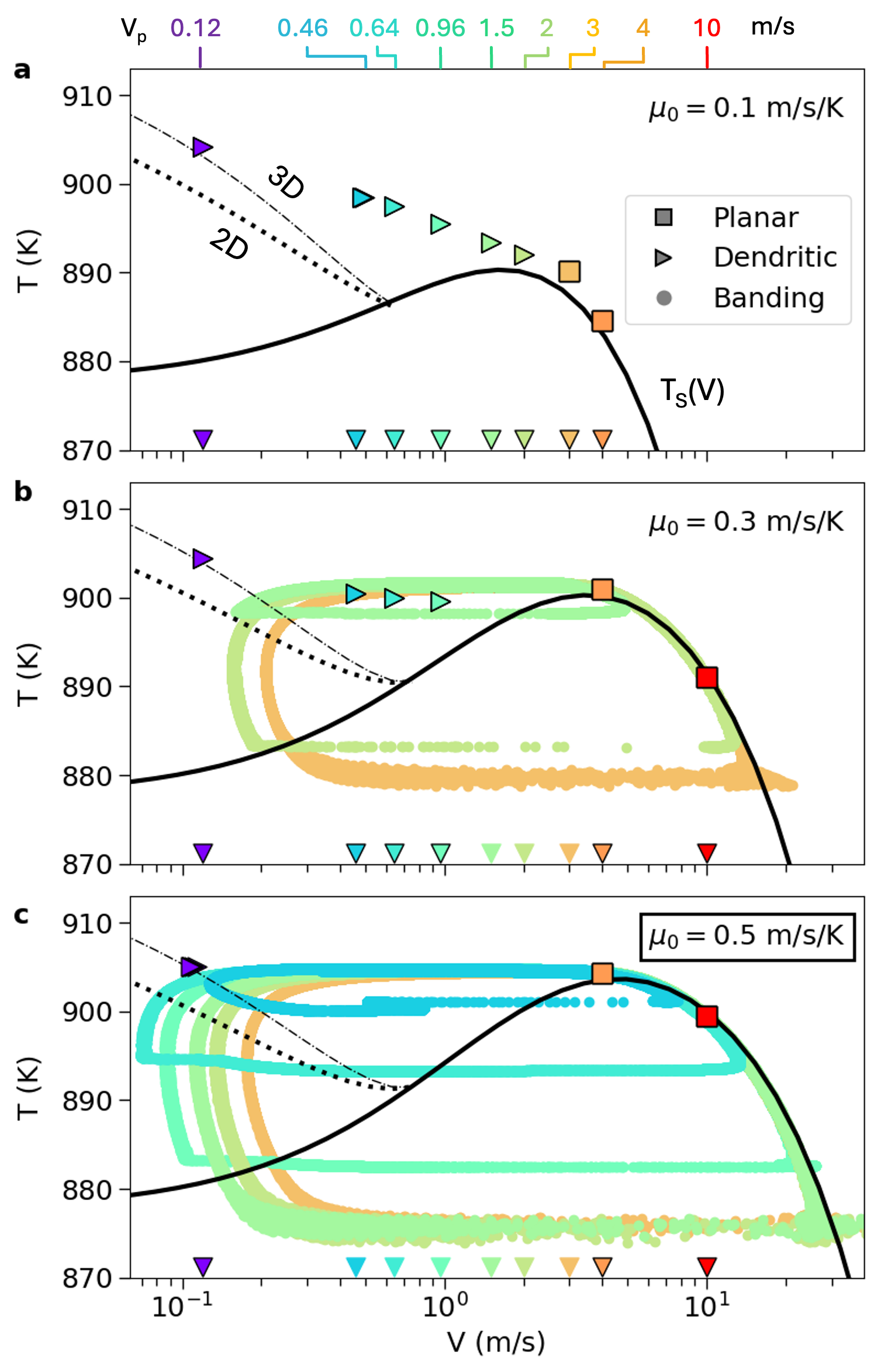}
    \caption{PF-calculated temperature at the most advanced interface point plotted against growth velocity for the Al-Cu alloy with $\mu_0 = 0.1$~(a), 0.3~(b), and 0.5~(c) m/s/K. 
    The nominal value $\mu_0 = 0.5$~m/s/K is highlighted with a black outline. 
    Triangles along the bottom $V$-axis mark the imposed isotherms' (i.e. final average growth) velocity, $V_p$. 
    Black outlines on triangle and square symbols signify no-banding (i.e. steady dendrite or planar front at constant $T$), while no outline indicates a banding cycle. 
    The solid black line shows $T_S(V)$ using the PF-calculated $k_V$ and $m_V$ (Fig.~\ref{fig:APPX_S_A}). 
    Dotted and dash-dotted black lines represent the KGT-predicted dendrite tip temperature, using 2D (dotted) or 3D (dash-dotted) version of the model (see Sec.~\ref{sec:kgt}).
    }
    \label{fig:AlCubandingcycle}
\end{figure}

\begin{figure}[b!]
\centering
    \includegraphics[width=.96\columnwidth]{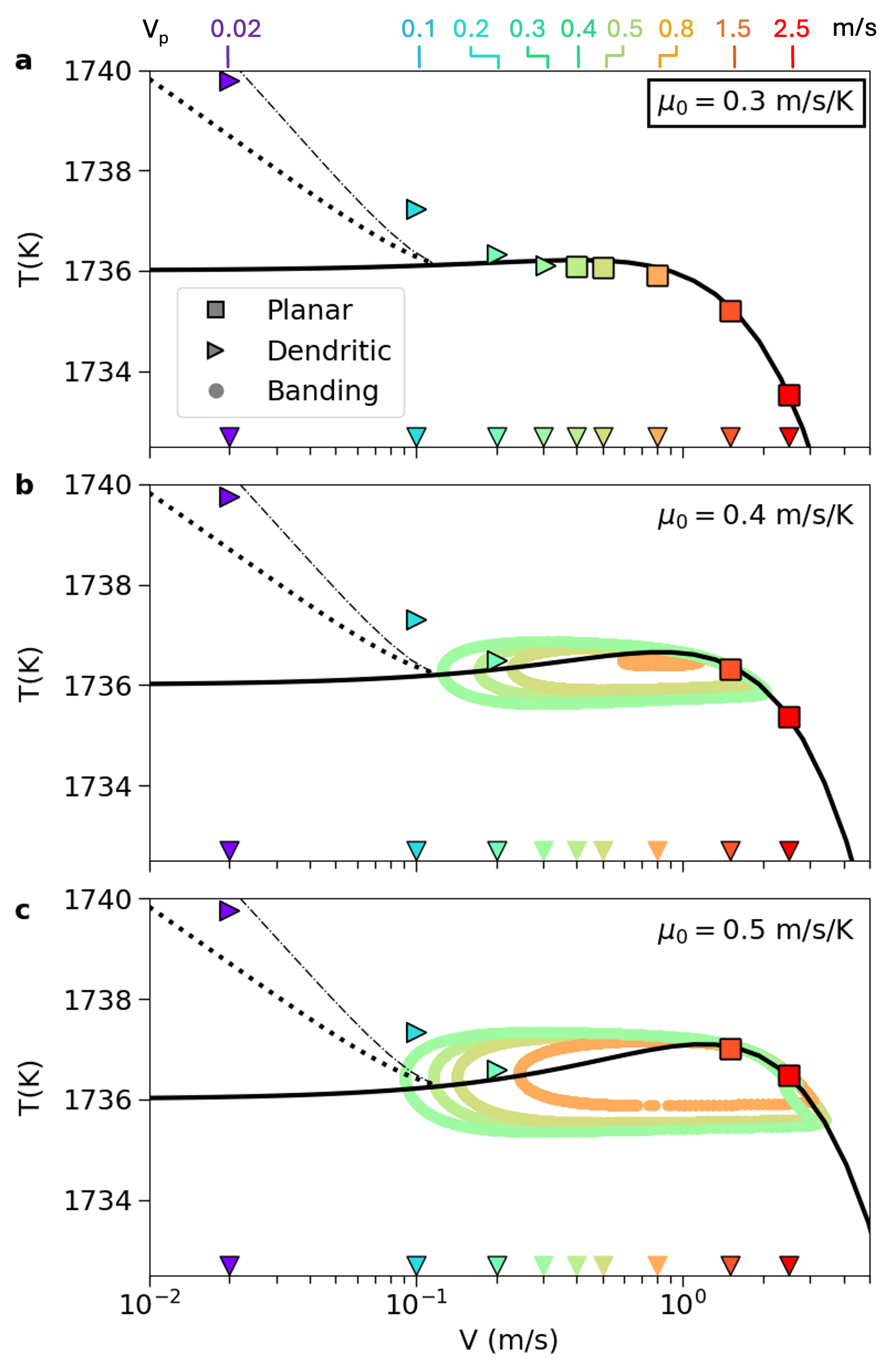}
    \caption{PF-calculated temperature at the most advanced interface point plotted against growth velocity (color symbols) for the Fe-Cr alloy with $\mu_0 = 0.3$~(a), 0.4~(b), and 0.5~(c) m/s/K. 
    The nominal $\mu_0 = 0.3$~m/s/K is highlighted with a black outline.
    The meaning of lines, colors, and symbols is the same as in Figure~\ref{fig:AlCubandingcycle}.
    }
    \label{fig:FeCrbandingcycle}
\end{figure}

\begin{figure}[b!]
\centering
        \includegraphics[width=.96\columnwidth]{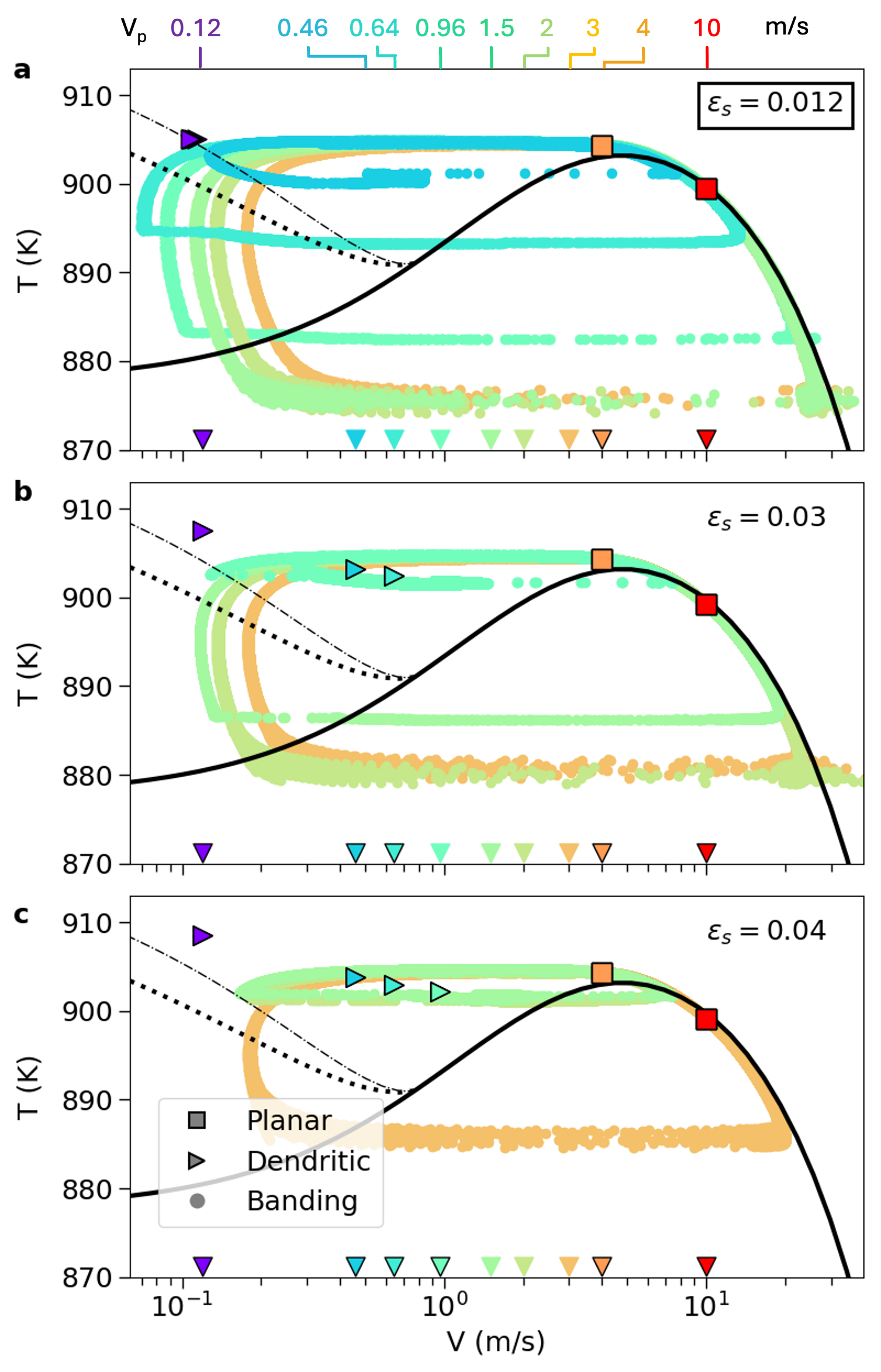}
        \caption{PF-calculated temperature at the most advanced interface point plotted against growth velocity for Al-Cu alloy with $\epsilon_s = 0.012$~(a), 0.03~(b), and 0.04~(c). 
        The nominal $\epsilon_s = 0.012$ is highlighted with a black outline.
        The meaning of lines, colors, and symbols is the same as in Figure~\ref{fig:AlCubandingcycle}.
        }
        \label{fig:AlCuEpsbandingcycle}    
\end{figure}

\begin{figure}[b!]
    \centering
        \includegraphics[width=.96\columnwidth]{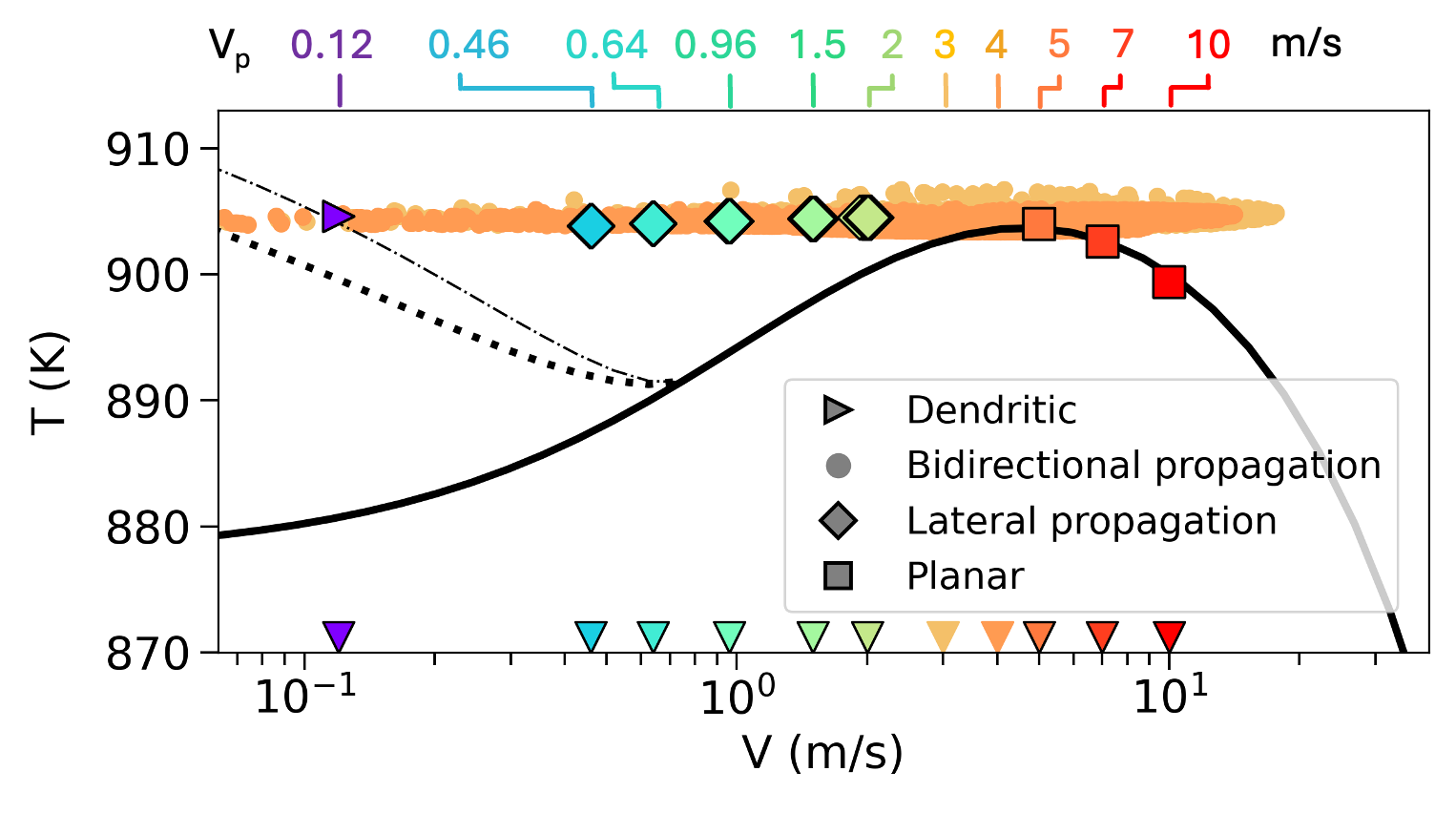}
        \caption{PF-calculated most advanced interface temperature plotted against growth velocity for Al-Cu alloy with nominal alloy parameters for the simulations coupled with a 1D thermal field.
        Colors and labels at the top indicate the imposed $V_p$. Right-pointing triangles denote steady dendritic growth, squares denote steady planar growth, diamonds denote lateral propagation, and circular symbols denote bidirectional propagation. Here, compact trajectories with black borders (e.g. diamonds) may correspond to propagating banded patterns and should not be interpreted as the absence of banded patterns.
        \label{fig:AlCu_lh_bandingcycle}    
}
\end{figure}

Figures~\ref{fig:AlCubandingcycle} to \ref{fig:AlCu_lh_bandingcycle} present plots of PF-predicted solidification front (i.e. dendrite tip or planar front) temperature versus velocity once the system has reached an established steady or oscillatory state. 
The solidification front is defined as the location of maximum $x$ coordinate of the solid-liquid interface ($\phi = 0$), corresponding to either the most advanced (lowest undercooling) cell/dendrite tip, the location of the planar interface, or the most advanced perturbation of the latter. 
Figs~\ref{fig:AlCubandingcycle} and \ref{fig:FeCrbandingcycle} show results for Al-Cu and Fe-Cr, respectively, for different values of the kinetic coefficient $\mu_0$.
Figure~\ref{fig:AlCuEpsbandingcycle} shows the results for the Al-Cu alloy with different values of the interface energy anisotropy $\epsilon_s$. 
Figure~\ref{fig:AlCu_lh_bandingcycle} shows the results for the Al-Cu with nominal alloy parameters considering the coupling to the surrounding thermal field. 

In each of these figures, the final PF-predicted $(T,V)$ trajectory appears as color symbols. Each simulation corresponds to a specific imposed isotherm velocity (i.e., a final average growth velocity), $V_p$, represented by a different color, and indicated by a downward-pointing triangle along the bottom $V$-axis. 
Markers and symbols outlined in black correspond to simulations exhibiting steady, e.g. dendritic or planar, morphologies growing at a constant $(T,V)$. In contrast, markers and symbols without outlines represent simulations that resulted in oscillatory growth, which appear in $(T,V)$ plots as cycles.
Black outlines symbols most often correspond to steady dendritic or planar growth (Figs~\ref{fig:AlCubandingcycle}-\ref{fig:AlCuEpsbandingcycle}). However, as discussed later, when latent heat is included (Fig.~\ref{fig:AlCu_lh_bandingcycle}), laterally propagating patterns may form banded structures while maintaining relatively steady $T$ and $V$.
In these figures, the thick solid black line corresponds to the solidus temperature $T_S(V)$, calculated using Eq.~\eqref{tsolidus} with PF-consistent $k_V$ and $m_V$ values from Figure~\ref{fig:APPX_S_A}, calculated as 1D steady-state PF solutions as mentioned in Section~\ref{method:phasefield} (also see Appendix~C in \cite{ji_quantitative_2024}). 
The KGT predictions of dendrite tip temperature, from Eqs~\eqref{KGT_main}-\eqref{KGTTipTemperature}, are also included, considering the PF-consistent $k_V$ and $m_V$, and either 3D (dashed-dotted line) or 2D (dotted line) versions of the model (see Section~\ref{sec:kgt}). 

\begin{figure*}[t!]
\centering
\includegraphics[width=\textwidth]{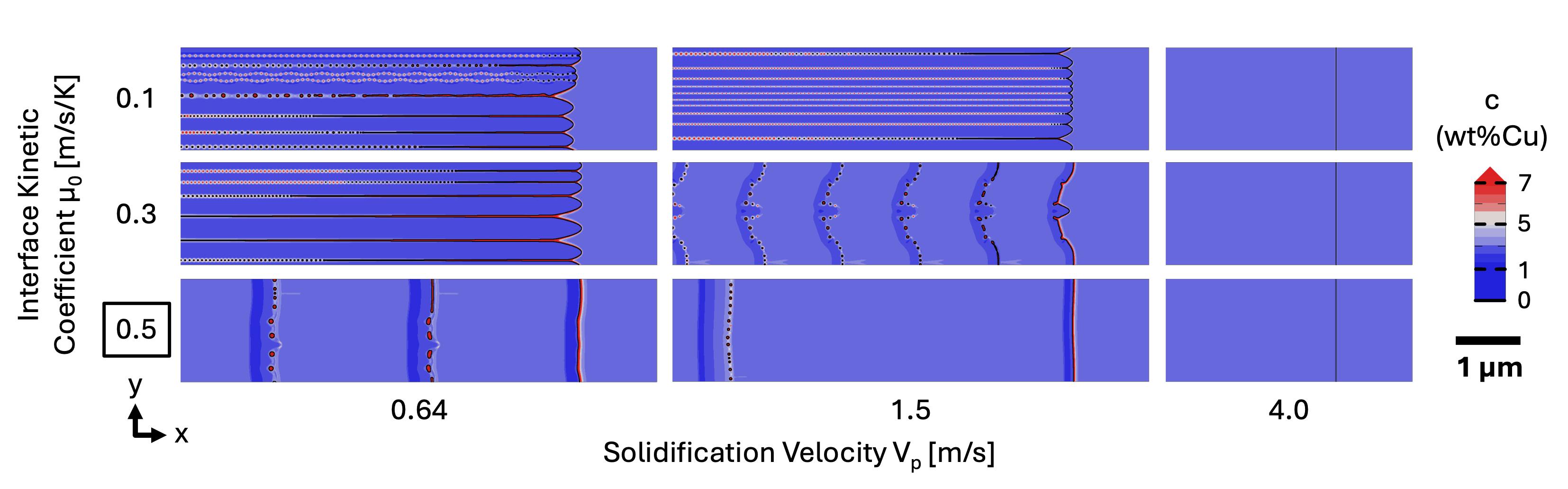}
  \caption{Final state of solute concentration field (color maps) and solid-liquid interface (black line) for selected ($\mu_0$, $V_p$) conditions from PF simulations of the Al-Cu alloy. The nominal $\mu_0 = 0.5$~m/s/K is highlighted with a black outline. 
}
\label{fig:AlCuMicros}
\end{figure*}
\begin{figure*}[t!]
\centering
\includegraphics[width=\textwidth]{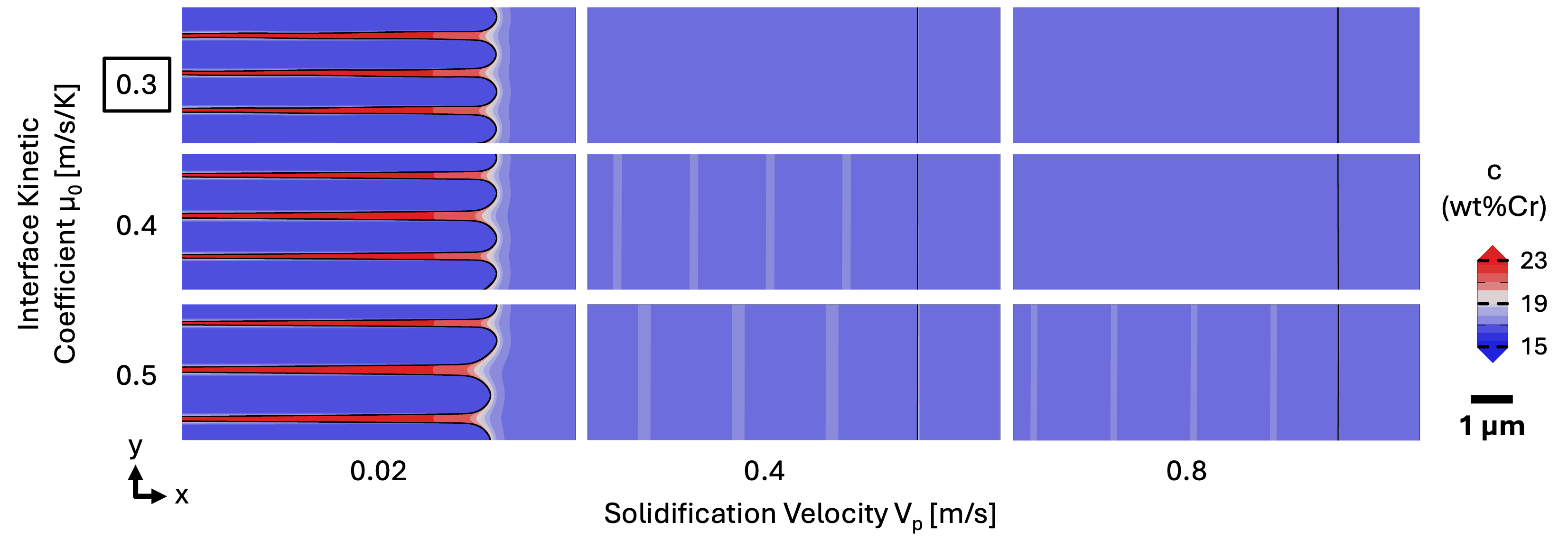}
  \caption{Final state of solute concentration field (color maps) and solid-liquid interface (black line) for selected ($\mu_0$, $V_p$) conditions from PF simulations of the Fe-Cr alloy. The nominal $\mu_0 = 0.3$~m/s/K is highlighted with a black outline.
}
\label{fig:FeCrMicros}
\end{figure*}
\begin{figure*}[t!]
\centering
\includegraphics[width=\textwidth]{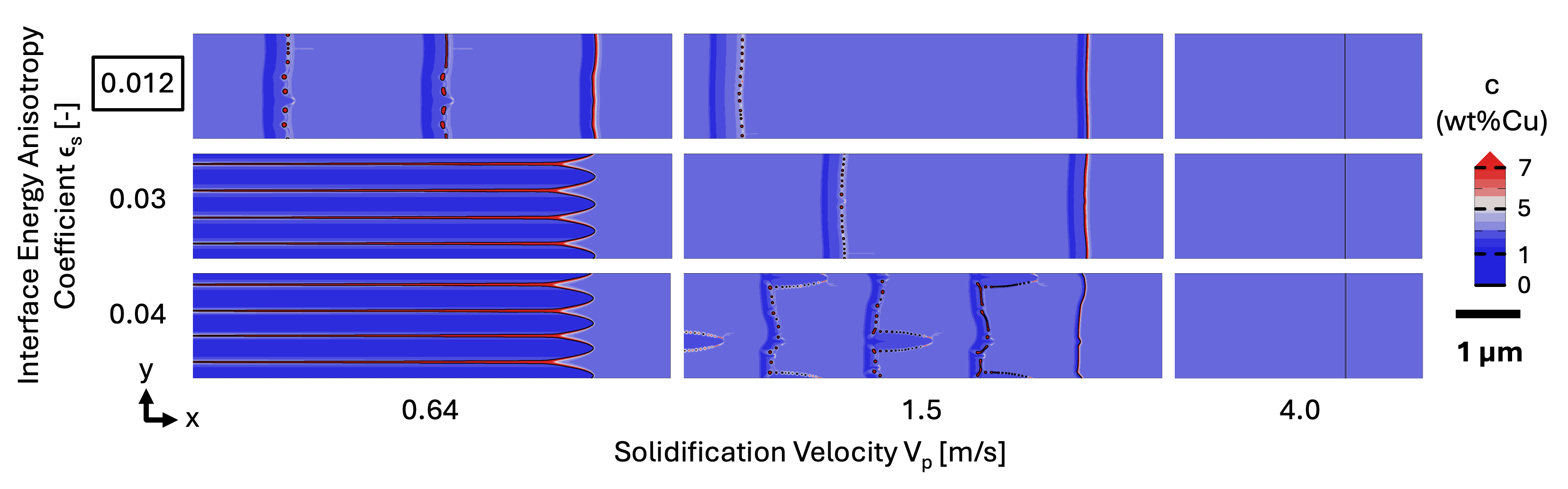}
  \caption{Final state of solute concentration field (color maps) and solid-liquid interface (black line) for selected ($\epsilon_s$, $V_p$) conditions from PF simulations of the Al-Cu alloy. The nominal $\epsilon_s = 0.012$ is highlighted with a black outline.
}
\label{fig:AlCuEpsMicros}
\end{figure*}
%
\begin{figure*}[t!]
\centering
\includegraphics[width=\textwidth]{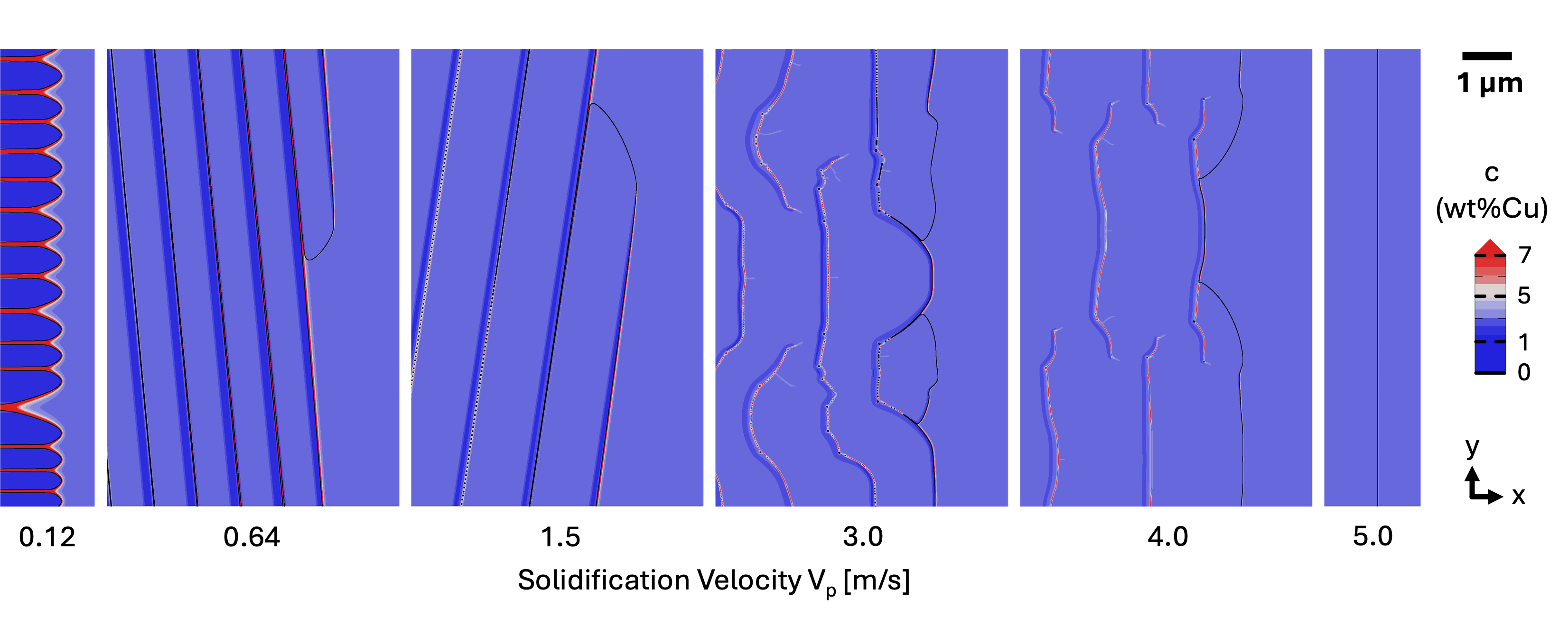}
  \caption{Final state of solute concentration field (color maps) and solid-liquid interface (black line) from PF simulations of the Al-Cu alloy with nominal parameters and thermal field solution. 
    A video of the microstructure evolution at $V_p=4.0~$m/s is attached as supplementary material.
}
\label{fig:AlCu_lh_Micros}
\end{figure*}

Figs~\ref{fig:AlCuMicros} and \ref{fig:FeCrMicros} show the final microstructures for selected values of ($\mu_0$, $V$) corresponding to tip temperatures shown in Figs~\ref{fig:AlCubandingcycle} and \ref{fig:FeCrbandingcycle} respectively.  
Fig.~\ref{fig:AlCuEpsMicros} shows a similar map for selected values of ($\epsilon_s$, $V$) in Al-Cu, corresponding to simulations represented in the $(T,V)$ plane in Fig.~\ref{fig:AlCuEpsbandingcycle}. 
Fig.~\ref{fig:AlCu_lh_Micros} illustrates microstructures for the Al-Cu simulations performed with thermal field coupling, corresponding to the $(T,V)$ plots of Fig.~\ref{fig:AlCu_lh_bandingcycle}.
In Figs~\ref{fig:AlCuMicros} to \ref{fig:AlCu_lh_Micros}, the color map shows the solute concentration of the respective alloy and black lines represent the solid-liquid interface ($\phi = 0$). The growth direction ($x+$) is shown left-to-right.

\begin{figure}[t!]
    \includegraphics[width=\columnwidth]{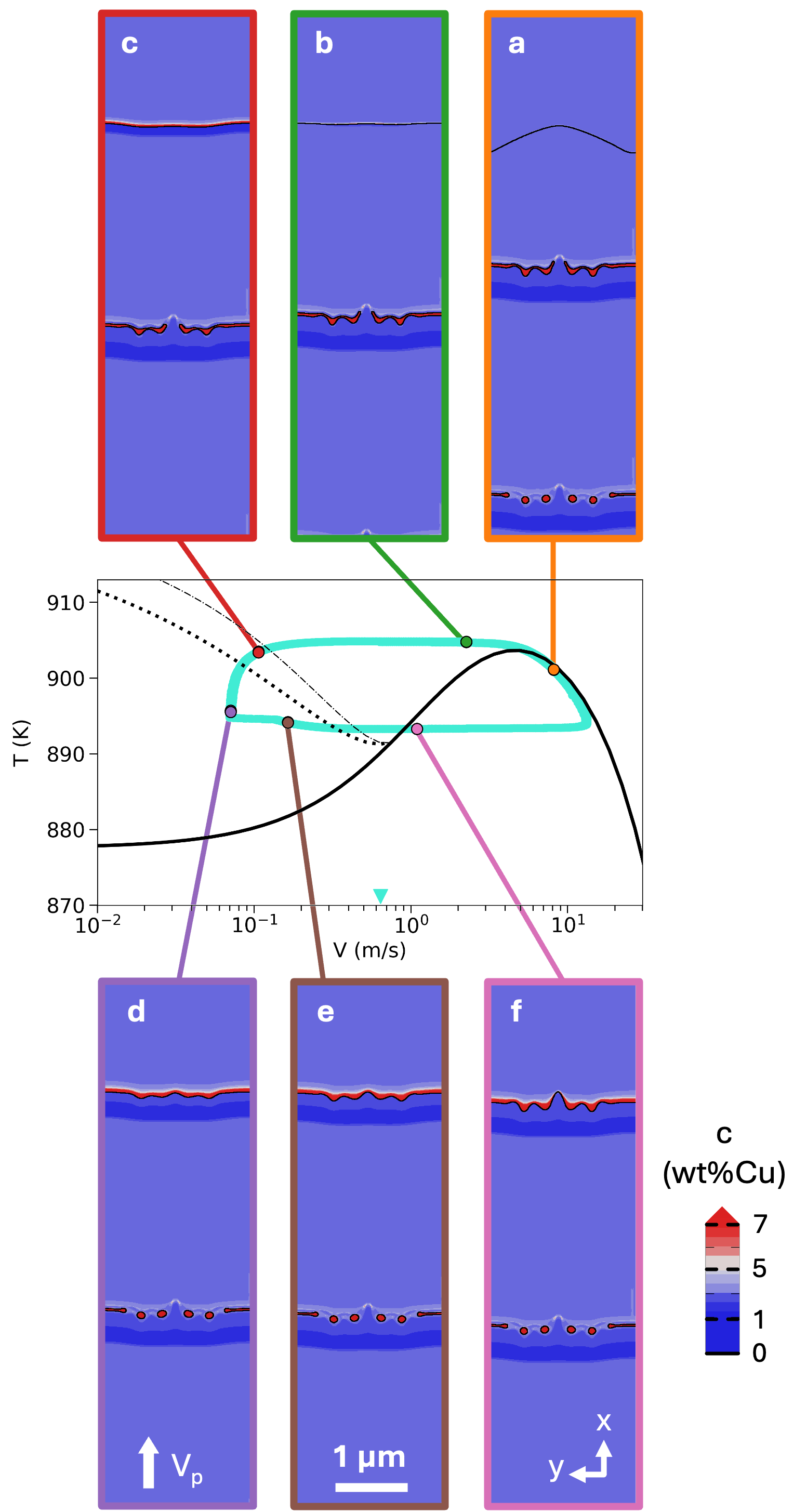}
        \caption{Tip temperature vs solidification velocity plot for the banding cycle in Al-Cu at $\mu_0 = 0.5$~m/s/K and $V_p = 0.64$~m/s. The solidus curve is shown in black and the banding cycle is shown in light blue. Panels (a)-(f) show the phase-field simulated microstructures at selected points within one banding cycle, namely at $t-t_0=$ (a) 0, (b) 0.180, (c) 0.839, (d) 3.67, (e) 4.17, and (f) 4.67 \textmu s.
        A video of the microstructure evolution in these conditions is attached as supplementary material.
    }\label{fig:AlCu_normalbanding}
\end{figure}

\begin{figure}[t!]
    \includegraphics[width=\columnwidth]{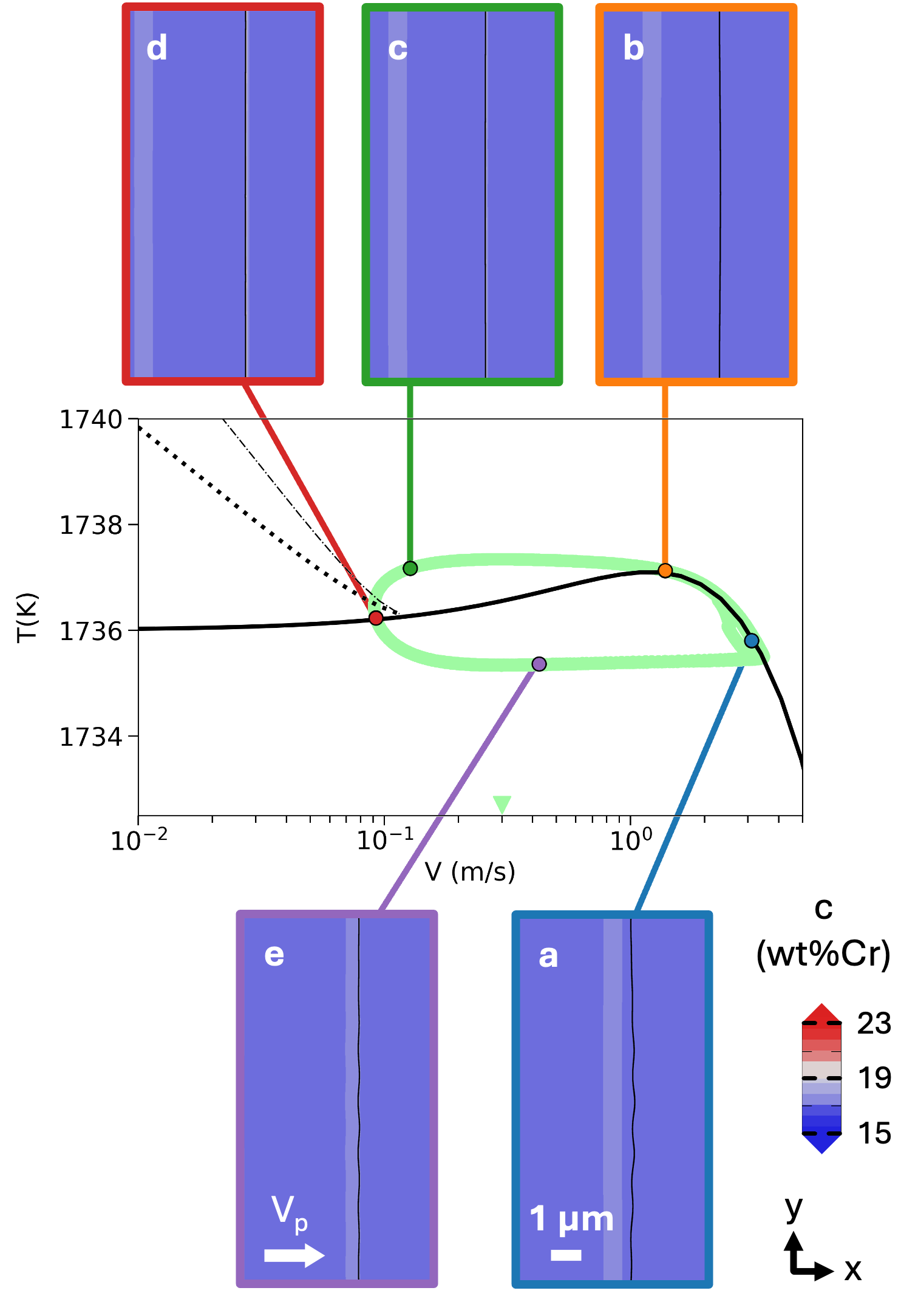}
        \caption{Tip temperature vs solidification velocity for the banding cycle in Fe-Cr at $\mu_0 = 0.5$~m/s/K and $V_p = 0.3$~m/s. The solidus curve is shown in black and the banding cycle is shown in light green. Panels (a)-(e) show the phase-field simulated microstructures at selected points within one banding cycle, namely at $t-t_0=$ (a) 0, (b) 0.464, (c) 2.47, (d) 6.93, and (e) 12.3~\textmu s.
        A video of the microstructure evolution in these conditions is attached as supplementary material.
    }\label{fig:FeCr_normalbanding}
\end{figure}

\begin{figure}[t!]
\centering
\includegraphics[width=\columnwidth]{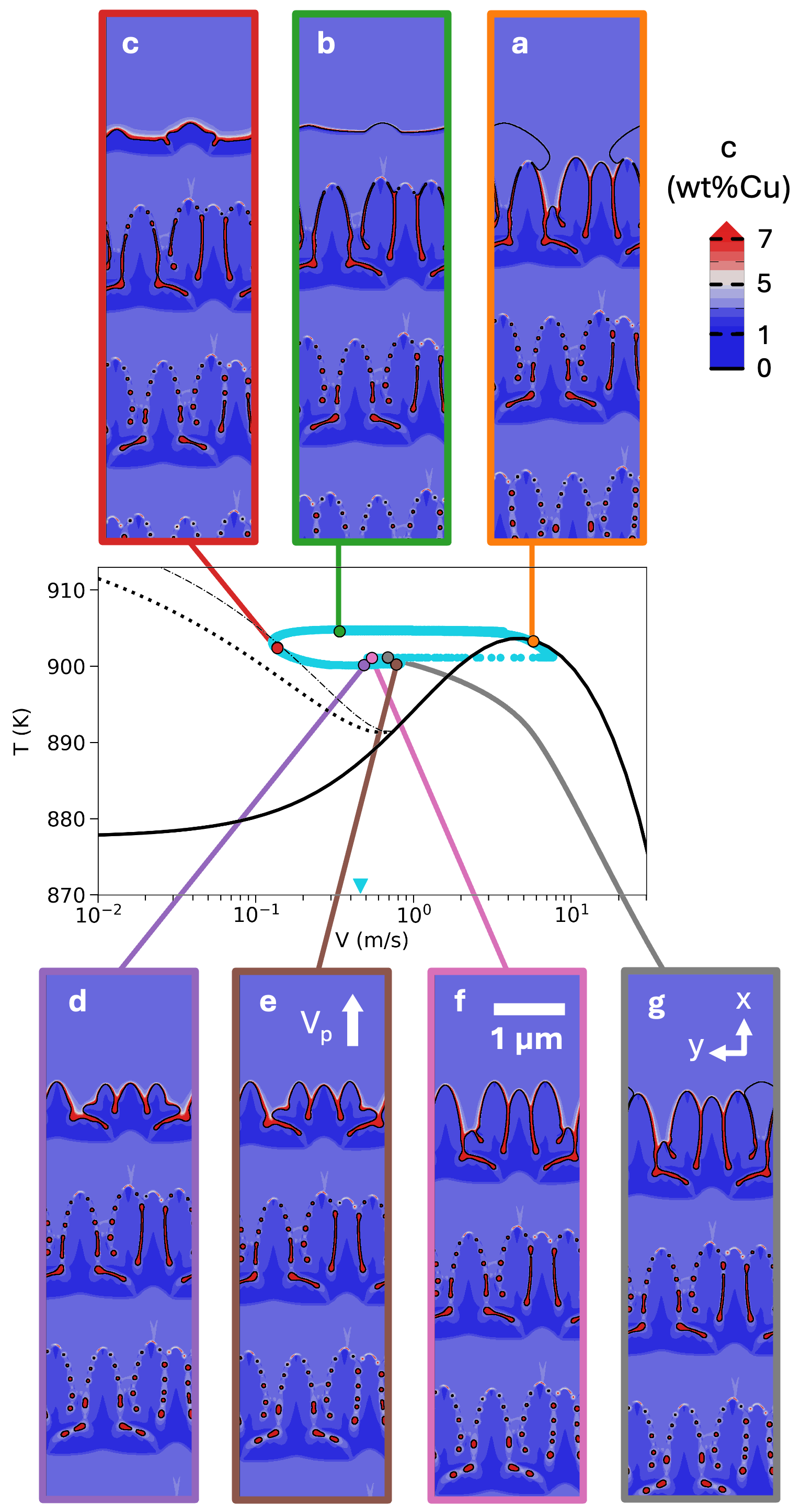}
  \caption{Tip temperature vs solidification velocity for the banding cycle in Al-Cu at $\mu_0 = 0.5$~m/s/K and $V_p = 0.46$~m/s. The solidus curve is shown in black and the banding cycle is shown in light blue. Panels (a)-(g) show the phase-field simulated microstructures at selected points within one banding cycle, namely at $t-t_0=$ (a) 0, (b) 0.160, (c) 1.84, (d) 3.66, (e) 3.84, (f) 4.50 and (g) 4.66 \textmu s.
    A video of the microstructure evolution in these conditions is attached as supplementary material.
}
\label{fig:AlCu_low_V_banding}
\end{figure}

In order to support the following discussions and to link the cycles in the $(T,V)$ plots with corresponding microstructure evolution during the banding oscillations, we provide a more detailed illustration of three selected cycles.
Figure~\ref{fig:AlCu_normalbanding} shows a banding cycle for the Al-Cu alloy with $\mu_0 = 0.5$~m/s/K and $V_p = 0.64$~m/s. Figure~\ref{fig:FeCr_normalbanding} shows a banding cycle for Fe-Cr parameters with $\mu_0 = 0.5$~m/s/K and $V_p = 0.3$~m/s. 
Figure~\ref{fig:AlCu_low_V_banding} shows a banding cycle corresponding to the Al-Cu alloy with $\mu_0 = 0.5$~m/s/K and $V_p = 0.46$~m/s.
In each of these figures, sub-panels show the microstructure state at different times within one given cycle. 

\section{Discussion} \label{sec:disc}

Banding morphologies, characterized by cyclical behavior in the tip temperature\,--\,velocity plots and alternating microstructural features, typically appear in a range of intermediate solidification velocities. This behavior is in good qualitative agreement with prior work, both experimental and computational, across several alloy systems \cite{tourret2024emergence, ji_quantitative_2024, carrard_about_1992, karma_dynamics_1992, karma_interface_1993, kurz_banded_1996}. 

First (Section~\ref{sec:disc:regular_cycle}), we describe the kinetics of typical banding cycles, using as examples the Al-Cu alloy with $\mu_0 = 0.5$~m/s/K and $V_p = 0.64$~m/s (Figure~\ref{fig:AlCu_normalbanding}), the Fe-Cr alloy with $\mu_0 = 0.5$~m/s/K and $V_p = 0.3$~m/s (Figure~\ref{fig:FeCr_normalbanding}), and the Al-Cu alloy with $\mu_0 = 0.5$~m/s/K and $V_p = 0.46$~m/s (Figure~\ref{fig:AlCu_low_V_banding}).
Next, we discuss the effect of the kinetic coefficient $\mu_0$ (Section~\ref{sec:disc:mu0}) and the interface excess free energy anisotropy $\epsilon_s$ (Section~\ref{sec:disc:eps}).  
Then, we briefly discuss the link between the occurrence of banding and the presence of an unstable region with $dT^*/dV>0$ (Section~\ref{sec:disc:dtdv}).
Finally, we analyze the effect of the latent heat release and diffusion on banding (Section~\ref{sec:disc:latent_heat}).

\subsection{Typical banding cycles}\label{sec:disc:regular_cycle}

The banding cycles illustrated in Figs~\ref{fig:AlCu_normalbanding}-\ref{fig:AlCu_low_V_banding} are representative of overall oscillatory behaviors observed across most simulations in three specific cases, namely: when the interface oscillates between cellular and planar (Fig.~\ref{fig:AlCu_normalbanding}), when the interface remains nearly planar through the cycle (Fig.~\ref{fig:FeCr_normalbanding}), and when the interface oscillates between dendritic and planar (Fig.~\ref{fig:AlCu_low_V_banding}).

\subsubsection{Cellular-planar cycle}

The banding cycle illustrated in Figure~\ref{fig:AlCu_normalbanding} corresponds to the Al-Cu alloy with $\mu_0 = 0.5$~m/s/K and $V_p = 0.64$~m/s.
The sequence begins at the high-velocity end (a), where a ``burgeoning instability'' has emerged at the tip of one cellular protrusion from the previous band, and the solid-liquid interface temperature follows the solidus curve. 
The pattern resulting from this burgeoning instability restabilizes as a new planar front in (b) as the temperature has increased along the solidus line and the velocity is now decreasing while the temperature remains steady. Panel (c), close to the lower end of the velocity range, yet still without significant change in temperature, shows a nearly planar interface, with noticeable solute segregation. The emergence of cellular instabilities at the interface in (d) occurs as the temperature decreases. These instabilities grow in magnitude by point (e) as the velocity begins to increase. Panel (f) shows how the instabilities have grown further at larger velocities while the temperature remains the same.
The rapid acceleration of this dendrite is accompanied by a substantial increase in solute trapping and the occurrence of another burgeoning instability of the dendrite tip (as discussed in \cite{ji_quantitative_2024}), while the temperature remains nearly constant. Ultimately, the growth velocity stops increasing when it reaches the solidus line in the $dT^*/dV<0$ region, after which it decelerates and the temperature increases following the solidus line, thus leading back to a microstructural state similar to point (a).

This oscillatory behavior matches reasonably well the description of banding in the literature. 
The nearly isothermal sharp increase and decrease of velocity are consistent with the picture that these occur almost instantly.
Indeed, as different stages in the cycle take place at very different time scales, the entire acceleration-deceleration stage (from $\approx$ (d) to (c)) typically occurs as a short velocity burst, such that most of the cycle duration is spent in the temperature decrease of the low-$V$ branch (from $\approx$ (c) to (d)).

In the classical description of banding oscillations, it is usually considered that the interface adopts a planar morphology when it follows the solidus temperature (at high $V$) while it has a mostly cellular or dendritic shape when closer to the stable dendritic branch (at low $V$).
The PF results depict a slightly more complex scenario.
Indeed, the low-$V$ branch, from (c) to (d), corresponds to the emergence of dendrites from the nearly planar interface in (c), as the temperature decreases. 
The nearly-planar interface in (c) exhibits significant solute segregation at this relatively low $V$, and hence undergoes the Mullins-Sekerka instability as it finds itself in a constitutionally undercooled state while the temperature decreases.
The sharp acceleration of the cellular front leads to the occurrence of the burgeoning instability toward the high-velocity end of the cycle, between (f) and (a).
These results indicate that the nearly planar state primarily corresponds to the isothermal high-temperature deceleration stage of the cycle, while the patterned (here, cellular) morphology corresponds to the low-$T$ acceleration stage. 
In turn, the morphological transition from planar to cellular morphologies takes place as the front temperature decreases in the low-$V$ portion of the cycle, and the transition from cellular to planar takes place as the temperature increases following the solidus line in the high-$V$ stage of the cycle.

\subsubsection{Fully planar cycle}

The banding cycle for Fe-Cr parameters with an increased $\mu_0 = 0.5$~m/s/K and $V_p = 0.3$~m/s,  illustrated in Fig.~\ref{fig:FeCr_normalbanding}, differs in that the interface remains mostly planar through the entire cycle. 
From (a) to (b), the planar interface temperature increases following the solidus line without any noticeable segregation due to the full solute trapping in the high-$V$ stage of the cycle.
The velocity decreases nearly isothermally until (c), where solute segregation begins to appear. 
The velocity reaches a minimum in (d) as the temperature decreases, until it reaches a nearly isothermal acceleration in (e), with a corresponding increase in solute trapping, until reaching the $dT^*/dV<0$ portion of the solidus line, leading to the subsequent temperature increase in (a). 
The nearly planar behavior illustrated here is representative of the oscillations observed in the Fe-Cr simulations.
These results show that the morphological transition between cellular/dendritic and planar is not strictly required for such oscillatory growth.
In actual microstructures, a compositional analysis might be required to assess the presence of such oscillatory growth, as the leftover traces are solely the alternating segregation bands (see Fig.~\ref{fig:FeCrMicros}) but no visible patterned region.

\subsubsection{Cellular-dendritic-planar cycle}

In the presence of morphological transitions during the oscillatory growth (i.e. here for Al-Cu), the lowest $V_p$ leading to banding (i.e. the velocity closest to the stable dendritic regime) exhibits an additional trace of morphological transition from cellular to dendritic before the burgeoning transition. 

This is illustrated in Fig.~\ref{fig:AlCu_low_V_banding} for Al-Cu ($\mu_0 = 0.5$~m/s/K) at $V_p = 0.46$~m/s.
In (a), at the high-velocity end of the cycle, the burgeoning instability has just occurred. The temperature increases as the velocity decreases, until reaching the maximum of $T_S(V)$, after which the temperature remains steady as the velocity decreases.
Meanwhile, the leading low-curvature interface pattern progresses laterally and re-establishes a nearly planar interface (b). At point (c), the velocity is lowest, solute segregation is noticeable, and traces of interface morphological instabilities begin to emerge. As the velocity increases at nearly constant temperature, the cellular protrusions of the interface grow and start transitioning to dendrites in (d)-(e). 
Between (e) and (f), clear dendrites with parabolic tips emerge, which occurs with a slight decrease in velocity and a minor increase in temperature.
After this cellular-to-dendritic transition, which occurs around $V\approx V_p$, the dendritic front accelerates again leading to the burgeoning instability in (g) as the velocity approaches the solidus line to complete the cycle. 
Here, the burgeoning instability emerges from the tips of dendritic sidebranches, which is consistent with previous observations \cite{ji_microstructural_2023,ji_quantitative_2024,tourret2024emergence}.
This behavior illustrated in Fig.~\ref{fig:AlCu_low_V_banding} appears to be common to the lowest $V_p$ leading to banding, as it is also present, for instance, in Fig.~\ref{fig:AlCuEpsbandingcycle} for $\epsilon_s = 0.04$ and $V_p = 1.5$~m/s as well as $\epsilon_s = 0.03$ and $V_p = 0.96$~m/s. 

\subsection{Effect of the kinetic coefficient} \label{sec:disc:mu0}

In both systems studied in this work, increasing the kinetic coefficient $\mu_0$ results in more pronounced banding behavior, extending the velocity range, and increasing the amplitude of tip temperature oscillations.

In Al-Cu (Fig.~\ref{fig:AlCubandingcycle}), banding occurs at the nominal value of $\mu_0 = 0.5$~m/s/K, over a wide velocity and tip temperature range, reproducing the expected banding behavior described in previous works \cite{ji_quantitative_2024,mckeown2016time}. 
Our simulations predict a slightly earlier onset of banding instability (around $V_p=0.46$~m/s) than what was seen in experiments (at $\approx 2$~m/s) \cite{mckeown2016time}. 
This may be linked to the existence of a bistable velocity range over which both steady dendrites and bands are stable \cite{ji_quantitative_2024}. 
To probe the maximum growth $V$ of a stable dendrite, one should, for instance, progressively increase the velocity $V_p$ until reaching the burgeoning instability (as in \cite{ji_quantitative_2024}).
However, here we directly impose a fixed $V_p$ for each simulation, which promotes banding over dendritic growth in the bistable region, and hence leads to a lower dendrite-to-banding threshold than in experiments where the velocity continuously increases \cite{mckeown2016time}.
When the kinetic coefficient is reduced to $\mu_0 = 0.3$~m/s/K, the banding window narrows as the amplitude of the cycles diminishes in both $T$ and $V$.
As the decrease of $\mu_0$ only leads to a moderate change in $V_{\max\{T_S\}}$, this narrowing of the $V_p$ range for banding is manifested by a lengthening of the stable dendritic branch and an increase of the banding onset velocity.
At $\mu_0 = 0.1$ m/s/K (Fig.~\ref{fig:AlCubandingcycle}a), banding is entirely suppressed, with only planar or dendritic morphologies emerging as stable.

The Fe-Cr alloy (Fig.~\ref{fig:FeCrbandingcycle}), at a nominal value $\mu_0 = 0.3$ m/s/K, does not typically exhibit banding during rapid solidification. This is consistent with our previous study on this alloy system \cite{mancias2025mapping}, where we discussed in detail the intermediate regime between dendritic and planar in the absence of banding.
Increasing $\mu_0$ from 0.3 to 0.4~m/s/K leads to the emergence of banding oscillations, which intensify with an increase in $(T,V)$ amplitudes when $\mu_0$ is further increased to 0.5~m/s/K. 
As discussed in Section~\ref{sec:disc:regular_cycle}, in contrast to the Al-Cu alloy, the banding microstructures observed in Fe-Cr (Fig.~\ref{fig:FeCrMicros}) do not exhibit pronounced dendritic features. 
Indeed, the banding cycles proceed with a mostly planar interface, which sometimes exhibits perturbations but no proper dendritic growth nor burgeoning instability.
We attribute this peculiar behavior to the Fe-Cr high equilibrium partition coefficient ($k_e=0.791$), resulting in a narrow temperature range for the occurrence of banding oscillations, illustrated by the maximum in the $T_S(V)$ curve (Fig.~\ref{fig:FeCrbandingcycle}) much less pronounced than in the Al-Cu system. 
In theory, banding oscillations could emerge as the solution of a one-dimensional problem, as was the case in earlier descriptions of the phenomenon \cite{carrard_about_1992, karma_interface_1993, kurz1996banded}.

Regions in $(c_\infty,V)$-space prone to oscillatory instability under a uniform perturbation can be predicted using the linear stability analysis (LSA) proposed by Karma and Sarkissian \cite{karma_interface_1993} (see Eqs~(15)-(19) and Figs~2-3 therein).
Here we solve this problem for parameters listed in Table~\ref{banding:PFM_params} and, for consistency with PF simulations, we use $k_V$ and $m_V$ from the 1D steady-state PF approximate solution (see Appendix C of \cite{ji_quantitative_2024}).
Under the FTA, we estimate the critical kinetic coefficients $\mu^*$ that mark the disappearance of the uniform oscillatory instability within the considered velocity range.
For the Al-Cu alloy, the LSA conditions yield $\mu^*\approx 0.04~$m/s/K, which is lower than the PF-estimated value $\gtrsim 0.1~$m/s/K (Fig.~\ref{fig:AlCubandingcycle}).
For the Fe-Cr, the LSA yields $\mu^*\approx 0.265~$m/s/K, which is much closer to the PF prediction of $\gtrsim 0.3~$m/s/K (Fig.~\ref{fig:FeCrbandingcycle}).
The LSA calculation is closer to the PF estimation for Fe-Cr, whose oscillatory interface remains nearly planar (see Figs~\ref{fig:FeCrMicros} and \ref{fig:FeCr_normalbanding}). 
This is a plausible explanation for the closer agreement, but other differences between the linear planar analysis and nonlinear PF calculations may also contribute. 
In particular, stability against the uniform mode does not guarantee stability against all transverse perturbations or exclude finite-amplitude patterned states.
The discrepancy between LSA and PF results also suggests additional effects that are not included in the LSA, such as the effect of the interface capillary anisotropy, discussed in the following sub-section.

\subsection{Effect of interface capillary anisotropy}\label{sec:disc:eps}

Focusing on the Al-Cu system, we investigated the effect of the surface energy anisotropy parameter $\epsilon_s$ (Fig.~\ref{fig:AlCuEpsbandingcycle}). 
The nominal value $\epsilon_s = 0.012$ (Fig.~\ref{fig:AlCuEpsbandingcycle}a) produces large, well-defined banding cycles, consistent with prior results in \cite{ji_quantitative_2024} and Fig.~\ref{fig:AlCubandingcycle}c. Increasing $\epsilon_s$ (Fig.~\ref{fig:AlCuEpsbandingcycle}b and c) leads to a progressive inhibition of banding somewhat similar to when reducing $\mu_0$.

Corresponding microstructures from these simulations are shown in Fig.~\ref{fig:AlCuEpsMicros}. 
An increase in $\epsilon_s$ promotes the emergence of dendrites, as well as a noticeable reduction in band spacing. 
This trend aligns with the physical intuition that increasing anisotropy stabilizes dendritic growth and inhibits transitions to planar growth modes, hence reducing the oscillatory response of the interface. Indeed, 3D simulations in \cite{ji_quantitative_2024} show that the transition from dendritic to banded structures arises from instabilities along dendrite grooves, which are modulated by anisotropy strength.

Beyond the effect of $\mu_0$ and $\epsilon_s$, another interesting difference emerges comparing Al-Cu and Fe-Cr in the effect of $V_p$ on the banding cycles. 
Indeed, in Al-Cu (Figs~\ref{fig:AlCubandingcycle} and \ref{fig:AlCuEpsbandingcycle}), for a given set of alloy parameters, the amplitude of the oscillations increases in both $T$ and $V$ as the average growth velocity $V_p$ increases. 
In contrast, in Fe-Cr (Fig.~\ref{fig:FeCrbandingcycle}), the oscillation amplitude in the $(T,V)$ plane shrinks as $V_p$ increases. 
While this difference may a priori be attributed to the difference in the presence/absence of morphological transitions, it remains to be further explored.

\subsection{Link between banding and velocity range with $dT^*/dV>0$ } \label{sec:disc:dtdv}

The occurrence of banding has been associated with an unstable range of $V_p$ where $dT^*/dV$ is positive \cite{carrard_about_1992, karma_dynamics_1992, karma_interface_1993, kurz_banded_1996}. 
For instance, in \cite{carrard_about_1992} the authors performed rapid solidification experiments on various compositions in different alloys (namely Al-Fe, Al-Cu, and Ag-Cu), showing that lower nominal solute concentrations reduce or even inhibit banding as the magnitude of $dT^*/dV$ is decreased.
The effect of the kinetic coefficient, discussed in Section~\ref{sec:disc:mu0}, can be inferred directly from this understanding.
Indeed, the region with $dT^*/dV>0$ is primarily due to the effect of solute trapping which raises the solidus temperature as $V$ increases, while kinetic undercooling works in the opposite direction by reducing $T_S$.
Considering Eq.~\eqref{tsolidus}, a reduction of $\mu_0$ results in an increased effect of kinetic undercooling ($V/\mu_k$) compared to that of solute trapping, hence reducing the height of the maximum of $T_S(V)$ and inhibiting banding activity. 
However, whether the $dT^*/dV>0$ condition is necessary or sufficient for banding remains to be addressed.

Results for Fe-Cr (Fig.~\ref{fig:FeCrbandingcycle}) mostly agree with this simple picture, with the almost flat $T_S(V)$ for nominal parameters (a) leading to a smooth transition from dendritic to planar growth, and higher $\mu_0$ (b,c), increasing the height of the $dT^*/dV>0$ region, leading to oscillatory growth.
However, results for Al-Cu (Figs~\ref{fig:AlCubandingcycle} and \ref{fig:AlCuEpsbandingcycle}) paint a different picture. 
Indeed, with reduced $\mu_0=0.1~$m/s/K (Fig.~\ref{fig:AlCubandingcycle}a), the region with $dT^*/dV>0$ is still clearly apparent, but the growth transitions smoothly from dendritic to planar without banding. 
Similarly, for an increased $\varepsilon_s=0.04$ (Fig.~\ref{fig:AlCuEpsbandingcycle}c), the velocity range leading to banding is significantly reduced, while the $T_S(V)$ curve is not affected by the interface energy anisotropy coefficient.

These results seem to indicate that the presence of a velocity range with $dT^*/dV>0$ is necessary for the occurrence of banding, but not a sufficient condition, as several other alloy parameters can play a role --- e.g., interface anisotropies.
The reduction of banding activity caused by an increase in $\epsilon_s$, discussed in Section~\ref{sec:disc:eps} (Fig.~\ref{fig:AlCuEpsbandingcycle}), serves as an illustration that other factors directly impact the occurrence and amplitude of banding cycles, even for an unchanged $T_S(V)$ curve.
Work in progress on other alloy systems also indicates that the $dT^*/dV>0$ criterion is a necessary but not sufficient condition to infer the occurrence of banding.

\subsection{Effect of latent heat}\label{sec:disc:latent_heat}

For Al-Cu with nominal alloy parameters, including latent heat release and diffusion substantially reduces band spacing and changes the propagation mode of the banded patterns. 
The temperature-velocity trajectories (Fig.~\ref{fig:AlCu_lh_bandingcycle}) and resulting microstructures (Fig.~\ref{fig:AlCu_lh_Micros}) differ significantly from those described in previous sections. 
Banded structures emerge either through lateral propagation of tilted patterns, as shown in Fig.~\ref{fig:AlCu_lh_Micros} for $V_p=0.64$ and 1.5~m/s, or through bidirectional lateral propagation, as illustrated for $V_p=3.0$ and 4.0~m/s. 
The supplementary video illustrates the latter case at $V_p=4.0$~m/s. 
Bidirectional propagation produces significant variations in the velocity of the most advanced point at nearly constant temperature, while the leading point of a steadily propagating tilted pattern can maintain nearly constant velocity and temperature.
Laterally propagating tilted bands were also reported in \cite{ji_quantitative_2024}. 
Their occurrence here with a 1D thermal field suggests that transverse temperature variations are not required for such titled patterns.

The reduction in band spacing is consistent with previous studies \cite{karma_interface_1993,ji_quantitative_2024}. 
For example, the spacing (measured in the $x$ direction) decreases from approximately 2.4 to 0.84~\textmu m at $V_p=0.64$~m/s and from approximately 5.7 to 1.4~\textmu m at $V_p=1.5$~m/s (see Figs~\ref{fig:AlCuMicros} and \ref{fig:AlCu_lh_Micros}), which is comparable in magnitude to the fourfold reduction reported at 0.96~m/s in \cite{ji_quantitative_2024}. 

While the present results do confirm a narrowing of the velocity range leading to an oscillatory growth mode, they do not exhibit a significant narrowing of the velocity range leading to banded microstructures. 
Rather, instead of bands stemming from an oscillatory growth, most of the banded patterns originate from lateral propagation of a different patterns.

Importantly, for $V_p=4.0$~m/s, our simulations lead to steady planar growth under FTA (Fig.~\ref{fig:AlCuMicros}), but to a pattern with bidirectional propagation when thermal coupling is included (Fig.~\ref{fig:AlCu_lh_Micros}). 
Coexistence of planar and banded states in the vicinity of the transition could be a possible explanation.
We indeed observed that different patterns could be stabilized for fixed experimental and alloy parameters --- e.g., for $V=0.96~$m/s, either ``wavy'' (see Fig.~11 in \cite{ji_quantitative_2024}) or straight titled patterns (Fig.~\ref{fig:AlCu_lh_Micros}) could be stabilized under different initial conditions and domain sizes.
In general, we observed that lateral propagation modes (either unidirectional or bidirectional) tend to periodically reproduce the interface pattern selected during the early transient stage of the simulation, hence suggesting a strong dependence on early pattern evolution history.
Bistability around transitions was already identified in \cite{ji_quantitative_2024}, however for the lower-$V$ transition between steady dendritic and oscillatory banded growth.

Further study, e.g. starting from a stable planar interface under a slowly decreasing velocity and small perturbations, remains necessary to completely identify not only approximate transition velocities but also the presence and extent of bistability regions. 
Simulations including a 2D thermal field would also need to be performed in order to rule out the 1D temperature field approximation as a potential source of discrepancies with previous studies. 

\section{Conclusions}\label{sec:conclusion}

In this work, we have used a quantitative phase-field model to investigate the occurrence and characteristics of the oscillatory banding instability during rapid solidification in two alloys, namely Al-3wt\%Cu and Fe-17wt\%Cr. These alloys were chosen to span a range of experimentally observed behaviors from strong banding (Al-Cu) to no reported banding (Fe-Cr). Our results highlight that the emergence of banding microstructures depends on a combination of thermodynamic and kinetic factors. 

Our results are consistent with the association of banding with a velocity range exhibiting $dT^*/dV > 0$, while showing that the solidus curve alone is insufficient to predict the occurrence of banding.
The interface kinetic coefficient $\mu_0$ strongly influences both the amplitude and velocity range over which banding occurs, with higher $\mu_0$ expanding the unstable regime. Moreover, a higher surface energy anisotropy $\epsilon_s$ tends to reduce banding activity by stabilizing dendritic growth. 
Our results also confirmed the crucial effect of latent heat release and diffusion, which substantially reduces the resulting band spacing and changes the propagation mode of the banded patterns.

We identified interesting differences in banding behavior between the two alloys. 
The Al-Cu alloy exhibits clearly patterned and solute-segregated regions related to the cellular and/or dendritic growth stage in the low-$V$ end of the banding cycle.
In contrast, Fe-Cr (with artificially increased $\mu_0$ to induce banding) was found to oscillate while retaining a nearly-planar interface (i.e., without destabilization into cells or dendrites).
These different behaviors also appear as a different effect of the average growth velocity $V_p$, with an increase of the $(T,V)$ oscillation amplitude in Al-Cu when increasing $V_p$, in contrast to a decrease of this oscillation amplitude in Fe-Cr. 
In Al-Cu, we also identified characteristic events of cellular-to-dendritic transition in the low-$T$ accelerating stage of the cycle, with a slight decrease in velocity and increase in temperature.

While further studies remain needed (including fully three-dimensional simulations, or a more detailed assessment of pattern coexistence),
our results bring valuable insight into the different susceptibility of alloys to banding. 
For instance, in addition to phase diagram features, the absence of banding in Fe or Ni alloys might possibly be attributed to their relatively higher interface energy anisotropy, most likely combined with other thermo-physical properties still to be explored.
We expect that our findings will help interpret experimental observations across multiple alloy systems and provide a computational foundation for predicting banding behavior in new metallic alloys. More broadly, they reinforce the idea that banding arises from a complex interplay of kinetic, thermodynamic, and morphological factors, each of which must be considered when interpreting microstructure evolution in the rapid solidification regime.

\section*{Acknowledgments}
JM, RT, and DT acknowledge financial support from the Spanish Ministry of Science via a Mar\'ia de Maeztu seal of excellence [CEX2018-000800-M] (JM), international collaboration project MiMMoSA [PCI2021-122023-2B] (RT) and a Ram\'on y Cajal grant [RYC2019-028233-I] (DT). 
RA and JM acknowledge support from AFRL through a sub-contract with ARCTOS, TOPS VI (165852-19F5830-19-02-C1). 
RA also acknowledges the Data-Enabled Discovery and Design of Energy Materials (D$^3$EM) program funded by NSF through Grant No. DGE-1545403, and partial support from DARPA under Grant No. HR0011-25-2-0009. JM was also supported by NSF through Grant No. 2328395.
Simulations were carried out at the Texas A\&M High Performance Research Computing (HPRC) Facility.

\section*{CRediT author statement}

{\bf Jos\'e Mancias}: Conceptualization; Methodology; Software; Validation; Formal analysis; Investigation; Data Curation;
Writing -- Original Draft; Visualization.
{\bf Rouhollah Tavakoli}: Methodology; Software; Formal analysis; Writing - Review \& Editing.
{\bf Raymundo Arr\'oyave}: Writing -- Review \& Editing; Supervision; Funding Acquisition.
{\bf Damien Tourret}: Conceptualization; Methodology; Formal analysis; Writing -- Review \& Editing; Visualization; Supervision; Funding acquisition.

\section*{Data Availability}
Data will be made available on request. 

\appendix
\section{Model convergence \& stability analysis}\label{sec:conv}
\setcounter{figure}{0}

\begin{figure*}[t!]
  \centering
  \includegraphics[width=1\textwidth]{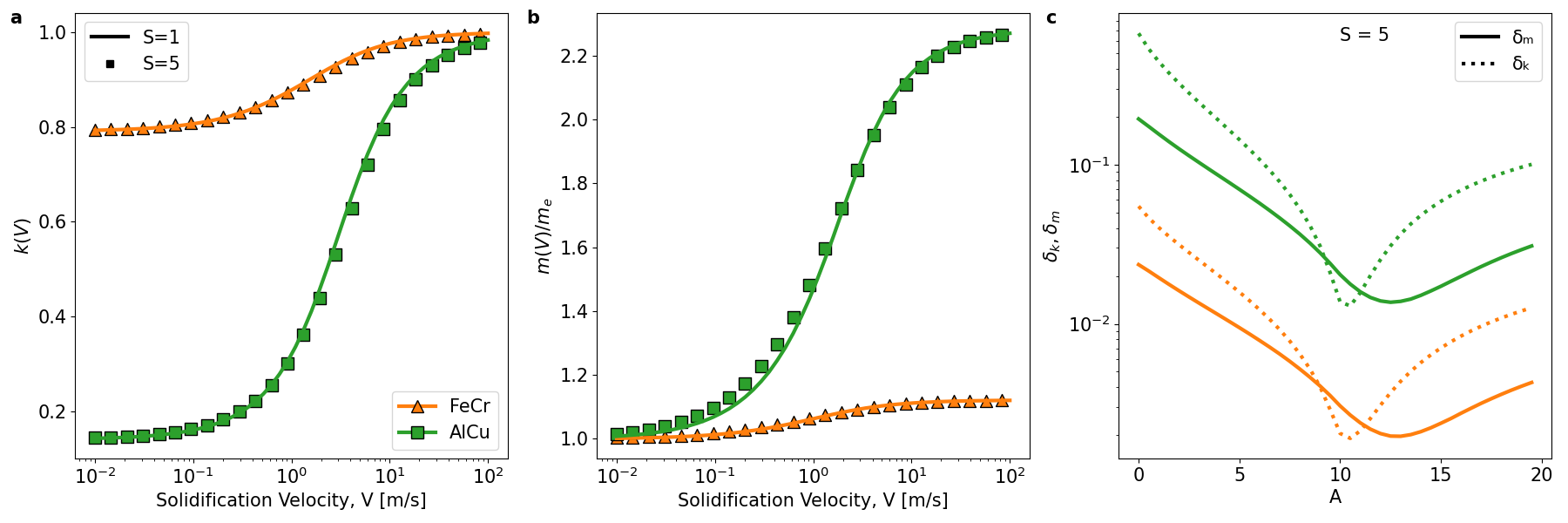}
  \caption{
  Results of the convergence analysis and validation of selected $(S,A)$ parameters for Al-Cu (green) and Fe-Cr (orange) alloys: (a) partition coefficient, $k_V$, and (b) ratio of liquidus slope with its equilibrium value, $m_V/m_e$, as functions of solidification velocity, comparing the reference case with $S=A=1$ (solid lines) and $S=5$ (symbols); (c) deviations $\delta_k$ (dotted) and $\delta_m$ (solid line) of the $k_V$ and $m_V/m_e$ curves, respectively, with $S=5$ for different values of the coefficient $A$ compared to the reference $S=A=1$ case, averaged across the full velocity range.
  }\label{fig:APPX_S_A}
\end{figure*}

To determine the interface-enhanced diffusivity parameter $A$ corresponding to a chosen interface scaling factor $S = W/W_0$, we carried out a convergence study with the phase-field formulation and parameter set given in Section~\ref{method:phasefield}. This strategy follows the procedure proposed by Ji et al. \cite{ji_microstructural_2023, ji_quantitative_2024}.

For each $S$, an optimal value of $A$ was selected by comparing the computed velocity-dependent partition coefficient $k_V$ and liquidus slope $m_V$ over a wide velocity range against the baseline case ($S=A=1$). With the stationary profile phase field $\phi$ assumed as $\phi_0(x) = -\tanh[x/(\sqrt{2}W)]$, the solute concentration field $c(x)$ can be numerically integrated from the steady-state solute transport equation:
\begin{equation} \label{appx:dcdx}
    \frac{dc}{dx} = (c_\infty - c) \frac{V}{D_L q(\phi)} + bc \frac{dg(\phi)}{dx}
\end{equation}
using the boundary conditions $c(\pm \infty) = c_\infty$. 
For a given $V$, the partition coefficient $k_V$ is calculated as the ratio of the solid-side concentration $c_s$, approximated as the nominal composition $c_\infty$, by the liquid-side concentration $c_l$, identified as the peak of $c(x)$ in the vicinity of the interface. The velocity-dependent liquidus slope $m_V$ is thus evaluated by numerically integrating:

\begin{equation} \label{appx:mvme}
    \frac{m_V}{m_e} = \frac{b}{(1-k_e)c_l} \int^{+\infty}_{-\infty} g'(\phi)c \frac{d\phi}{dx}dx
\end{equation}

After computing $k_V$ and $m_V$ across the specified velocity range for each parameter set $(S, A)$, their deviations from the reference case $(S = A = 1)$ are quantified using the relative errors $\delta_k$ and $\delta_m$, e.g. using discrete averages of the absolute relative deviations over all sampled velocities:

\begin{alignat}{2}
\delta_k &= \Big\langle \frac{|k_S - k_1|}{k_1} \Big\rangle, \quad
& \delta_m &= \Big\langle \frac{|m_S - m_1|}{m_1} \Big\rangle
\end{alignat}
where $k_1$ and $m_1$ correspond to the reference values at $S=1$, and $k_S$ and $m_S$ are the results for $S \neq 1$.

Equations~\eqref{appx:dcdx} and \eqref{appx:mvme} were integrated numerically using a custom Python script, sampling 30 velocities spaced logarithmically between $10^{-2.7}$ and $10^{2.7}$ m/s. 
Figs~\ref{fig:APPX_S_A}a and \ref{fig:APPX_S_A}b respectively show $k_V$ and $m_V$ for the two alloys, comparing the upscaled interface values with $(S,A)$ as listed in Table~\ref{banding:PFM_params} (symbols) and the reference case with $S=A=1$ (solid lines). 
The agreement between the reference case and the results with an upscaled interface is overall excellent, with a slight deviation for the lower value of $k_e$.
For $S=5$, the values of $\delta_k(A)$ and $\delta_m(A)$, averaged over the entire velocity range, are shown in Figure~\ref{fig:APPX_S_A}c. 
Interestingly, in spite of the significantly different alloy parameters, the minimum of $\delta_k$ is systematically close to $A\approx10.4$, and the minimum of $\delta_m$ remains close to $A\approx12.7$, while the two curves intersect at $A\approx11.1$. 
The order-of-magnitude difference between $\delta_k$ and $\delta_m$ for the different alloys is mostly attributed to the difference in the equilibrium partition coefficient.
Most values of $A$ between 10.5 and 12.5 would lead to reasonable results. 
Here we chose $A=11$, close to the intersection of $\delta_k$ and $\delta_m$ curves for Fe-Cr, while we kept $A=12$ for consistency with previous published studies of the Al-Cu system.

\begin{figure*}[t!]
  \centering
  \includegraphics[width=.8\textwidth]{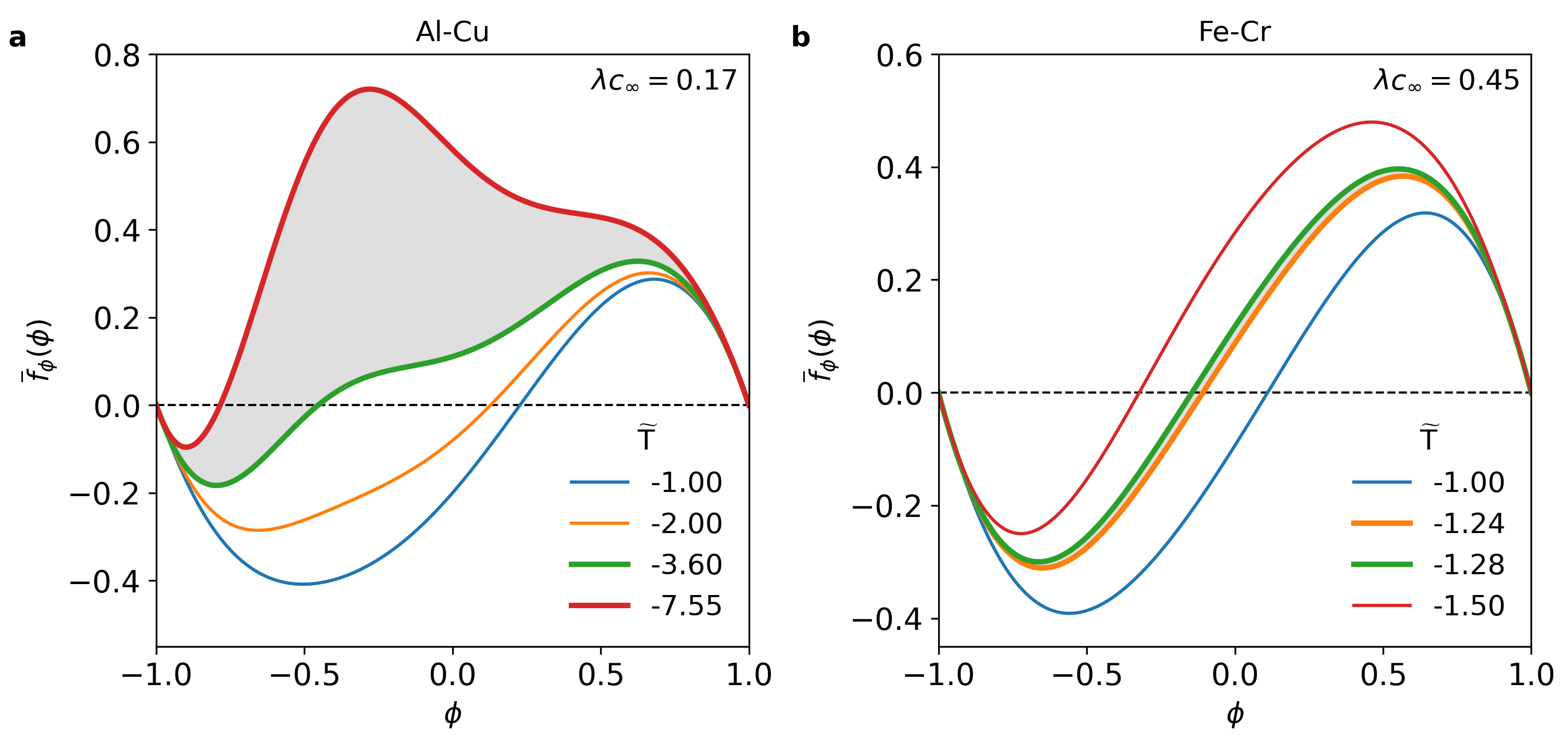}
  \caption{
    Stability analysis of the alloys considered in this study: representative $\bar{f_\phi}(\phi)$ curves at selected values of $\widetilde{T}$ for (a) Al-Cu and (b) Fe-Cr. In each plot, thicker lines correspond to the maximum and minimum $\widetilde{T}$ reached during the widest banding cycle reported in Section~\ref{sec:results}, with the gray shaded region thus indicating the range of undercooling spanned during banding oscillations.
    All plots correspond to $S=5$ as used in the PF simulations.
  }\label{fig:stabilityAnalysis}
\end{figure*}

In addition to the identification of optimal $(S,A)$ values, we also need to comment on the suitability of the model to the alloys explored here.
Indeed, we use the model referred to as Model I in \cite{ji_quantitative_2024}, which was originally developed for dilute binary alloys.
This model may exhibit a spurious minimum in free energy at intermediate values $\phi\neq\pm1$ for a given range of driving force (i.e. undercooling), in particular for alloys with high $c_\infty$ and low $k_e$. 
This is due to the phenomenological formulation of the free energy density, which ensures a stationary hyperbolic tangent profile of $\phi$ across the interface and provides enhanced numerical stability.
Following a similar analysis as developed in \cite{ji_quantitative_2024} (see Fig.~3 therein), the presence of spurious local minima can be visualized by plotting $\bar{f_\phi}(\phi)\sim-\partial f_{AB}(\phi,c_\infty,T)/\partial\phi$, where $f_{AB}$ is the bulk free-energy density of a binary A-B mixture, with 
\begin{equation} \label{eq:find_safe}
    \bar{f_\phi}(\phi) = \phi - \phi^3 - \widetilde{\lambda}g'(\phi)\big(1 + \widetilde{T} e^{b[1+g(\phi)]} \big)
\end{equation}
with $\widetilde{\lambda} \equiv \lambda c_\infty$ and $\widetilde{T} = (T - T_M) / (m_e c_\infty)$. 
The resulting $\bar{f_\phi}(\phi)$ curves are shown in Fig.~\ref{fig:stabilityAnalysis} for (a) Al-Cu and (b) Fe-Cr alloys for $S=5$ with different representative undercooling values ($\widetilde{T}$).
The gray shaded area between thicker lines represents the range of temperatures explored in all banding simulations reported in this article, considering both nominal alloy parameters and parametric studies with modified $\mu_0$ and $\epsilon_s$.

Both Al-Cu and Fe-Cr fall within the ``safe'' region, exhibiting only the expected minima at $\phi=\pm1$ for any value of $\widetilde T$, which could be readily inferred from the values of $k_e$ and $\widetilde \lambda$ (respectively listed in Table~\ref{banding:PFM_params} and Fig.~\ref{fig:stabilityAnalysis}) falling into the safe region illustrated in Fig.~3a of \cite{ji_quantitative_2024}.

In summary, results illustrated in Figs~\ref{fig:APPX_S_A} and \ref{fig:stabilityAnalysis} validate that the model (Model I from \cite{ji_quantitative_2024}) is appropriate for the selected alloys, in spite of their significantly different parameters (Table~\ref{banding:PFM_params}).
For Fe-Cr with $c_\infty=0.17$, the fact that the assumption of a dilute binary approximation remains valid is justified by the nearly linear shape of liquidus and solidus lines and the high equilibrium partition coefficient $k_e=0.791$.
The fact that a spurious local minimum of the free energy density at an intermediate value of $\phi$ is not a major issue here is linked to the fact that we selected alloys that do not have both low $k_e$ and high $c_\infty$ (but only one of these features at once).
Interestingly, results from Fig.~\ref{fig:APPX_S_A} suggest that the optimal choice of $(S,A)$ is largely independent of alloy parameters, which is also consistent with results obtained for a Mg-Nd alloy in \cite{tourret2024emergence}.

\vfill

\bibliography{citations}

\end{document}